\documentclass[a4paper,fleqn]{cas-sc}

\usepackage[authoryear]{natbib}
\usepackage{placeins}

\newtheorem{proposition}{Proposition}

\def\tsc#1{\csdef{#1}{\textsc{\lowercase{#1}}\xspace}}
\tsc{WGM}
\tsc{QE}
\tsc{EP}
\tsc{PMS}
\tsc{BEC}
\tsc{DE}

\begin{document}
\let\WriteBookmarks\relax
\def\floatpagepagefraction{1}
\def\textpagefraction{.001}

\shorttitle{Cross-city prediction of bus transfer locations}

\shortauthors{ et~al.}

\title[mode=title]{When does aligning journeys by bearing improve cross-city prediction of bus transfer locations?}

\author[1]{Yue Liu}[style=chinese]
\ead{liuyue@chd.edu.cn}

\author[1]{Yu Li}[style=chinese]
\ead{ly17685456531@163.com}

\author[1]{Yajuan Deng}[style=chinese]
\ead{yjdeng@chd.edu.cn}

\author[1]{Guohua Liang}[style=chinese]
\ead{lgh@chd.edu.cn}
\cormark[1]

\affiliation[1]{organization={School of Transportation Engineering, Chang'an University},
    city={Xi'an},
    postcode={710064},
    country={China}}

\cortext[cor1]{Corresponding author}

\begin{abstract}
Bus agencies may know the endpoints of single-transfer journeys yet have few observations of where passengers change buses. We use origin--transfer--destination (OTD) coordinates to align journeys from other cities by bearing and pool second boarding locations conditional on origin--destination (OD) distance. A geographic model uses the same endpoints to learn how the spatial distribution varies with bearing. Alignment lowers expected log loss precisely when the saving in approximation and transfer error exceeds the information that bearing retains about aligned locations at a given distance. We reserved 1,294,233 of 3,942,562 journeys for evaluation, using two cities to predict the third in turn. Alignment reduced mean log loss by 0.091 nats per journey in Xi'an (China), 0.644 in Santiago (Chile) and 0.263 in Salvador (Brazil). The gains remained positive when the geographic model weighted mixture components by angular similarity. Even at equal discrepancies in bearing moments, the gain depended on which bearings became more frequent. When OD distance doubled at a fixed bearing, the fitted mean perpendicular distance from the second boarding to the OD line rose by 24--29\%. At equal training sample sizes, alignment narrowed the loss gap between training elsewhere and locally. Calibrating the aligned forecast with 25 local journeys raised mean loss in all three cities. With 500 journeys it lowered loss in all 50 draws per city. Interactive figures show how gains from alignment and calibration vary with local sample size. The initial forecast lets agencies estimate second boardings near interchanges and assess the value of local revisions.
\end{abstract}


\maketitle

\section{Introduction}
\label{sec:introduction}

A bus network can connect many more pairs of stops than its individual routes serve directly. With a given fleet, an agency can spread vehicles across routes offering direct connections or concentrate them on fewer, more frequent routes and rely on passengers to change buses. Which arrangement serves a city best depends on the distribution of activity centres, the volume of demand and the cost passengers attach to changing vehicles \citep{fielbaum2016optimal}. As Barcelona expanded its Nova Xarxa bus network, \citet{badia2017network} followed four of the original routes. They estimated that the share of journeys involving a transfer on these routes rose from 11.2\% in the first phase to 26.4\% in the third.

Where on the network does this demand for connections arise? Consider two passengers who start and end their bus journeys at the same stops. Each changes buses once. One changes near the origin and travels most of the way on the second bus. The other makes the longer trip on the first bus and changes near the destination. Both appear in the same entry of an origin--destination (OD) matrix for journeys with one transfer. Yet shortening the walk between connecting stops near the origin would help only the first passenger. Even within an interchange, the cost of changing vehicles can vary from one connection to another \citep{guo2011inconvenience}.

Knowing where passengers change buses helps planners decide which connections to improve first. In The Hague, \citet{yap2019sync} used transfer flows between stops to identify transfer hubs and the groups of lines within each hub that warranted priority for timetable coordination. A hub could handle substantial traffic by attracting a small share of the flow from each of many OD pairs. If another interchange is more likely for every pair, assigning each journey to its most likely interchange would give this hub no predicted demand. We therefore estimate, for each journey with one transfer, the probability that the passenger boards the second bus in a given area. Summing these probabilities over journeys gives the expected number of second boardings there.

Estimating these probabilities is difficult when the endpoints are better documented than the intermediate stops. Linking fare transactions to vehicle locations can help reconstruct the sequence of boardings and alightings that makes up a journey \citep{gordon2013linked}. An OD matrix compiled from these journeys retains the volume of travel between each pair of endpoints but omits the intermediate stops. Suppose a planner has the matrix for journeys involving one change of bus and can recover the second boarding location for only a small sample. Even a busy OD pair may contribute few observations to that sample. One way to obtain a forecast for such a pair is to draw on the more extensive records of both legs held by other cities.

The line joining the origin and destination provides a spatial reference common to journeys on different networks. In Brisbane, \citet{chia2020transfer} used the position of a transfer relative to this line to measure public transport accessibility. In Xi'an, \citet{li2027transfer} found greater dispersion of transfer locations along the OD line than across it. In origin--transfer--destination (OTD) coordinates, each transfer is described by its position along the line and its offset to either side. These studies suggest what to measure on each network. The question for a city with few observations is which features of the distribution estimated elsewhere will help predict its own transfers.

An elongated pattern in a citywide sample leaves open how the distribution should turn with an individual journey. Consider two journeys of equal straight-line OD distance with the same midpoint, one heading east and the other north. The direction from origin to destination defines the journey bearing. If transfers concentrate along the OD line, turning the high-density region of the eastbound journey through a right angle may give a good prediction for the northbound journey. Now suppose that both journeys use a busy east--west corridor. Transfers on the northbound journey may also concentrate along that corridor. Rotating the journeys to a common bearing brings the concentrations together in the first case and places them at right angles in the second.

When does alignment by bearing improve prediction in a new city? A forecast based on the midpoint and OD distance alone treats the two journeys alike. A gain over this forecast combines the value of knowing the bearing with the value of a particular rule for using it. To isolate the value of the rule, we compare two forecasts that use the same endpoints. The geographic forecast measures displacement from the OD midpoint along fixed east and north axes. It learns from the source cities how the distribution of these displacements varies with bearing at each OD distance. The aligned forecast rotates each journey to a common bearing and pools observations across bearings at that distance. For a new journey, it rotates the resulting density back onto the target city's map.

Suppose that eastbound journeys are common in the source cities and northbound journeys are rare. In the target city, the opposite holds. Alignment allows the many eastbound observations to inform predictions for northbound passengers. It also discards any information that bearing still carries about transfer locations after rotation. A planner can measure how much the mix of bearings differs between cities from their OD matrices alone. We examine whether the size of this difference is enough to anticipate the gain from alignment.

Even if a distribution turns with the journey, its width need not grow in proportion to OD distance. Consider two passengers who board the same trunk service at the same stop but travel different distances on it. If the stop lies a kilometre from each passenger's OD line, that offset represents a smaller proportion of the longer OD distance. We compare two ways of describing the same locations after rotation. One retains distances in kilometres and the other divides both coordinates by OD distance. Both forecasts condition on OD distance as a continuous variable. Comparing them shows how scaling affects the ability of a fitted distribution to describe transfers across journeys of different lengths.

Once local observations become available, when should the city revise the forecast? The preferred way to transfer a travel model can depend on the size of the local sample \citep{karasmaa2007transfer}. A small sample might suggest, for example, that passengers change closer to the origin than the source forecast predicts. Moving probability towards the origin may improve later predictions if the pattern persists. To judge the value of the revision, we retain the original forecast and compare it with forecasts calibrated on successively larger local samples. Comparing only the two calibrated forecasts could favour alignment even if the original aligned forecast gave better predictions than either of them.

We compare the forecasts on the map of the target city. For each journey we measure loss by the negative logarithm of the predictive density per square kilometre at the observed second boarding. We show that alignment lowers expected log loss if and only if the reduction in approximation and transfer error exceeds the information that bearing still provides about the aligned location at a given OD distance. When a geographic model already predicts the distribution well for each bearing, pooling has little scope to reduce these errors.

We test the forecasts in Xi'an (China), Santiago (Chile) and Salvador (Brazil). We use records from two cities to predict journeys in the third and repeat the comparison for each target city. Alignment reduced mean log loss in all three cities. In a separate comparison with equal training sample sizes, alignment helped more when the records came from other cities than when they came from the target city itself. Reweighting journeys revealed that even at the same discrepancy in bearing moments between cities, the gain depended on which bearings became more common. Scaling by OD distance brought a further gain only in Santiago under the main specification.

In each city, calibrating the aligned forecast with 25 local journeys raised mean loss, whereas using 500 lowered it. At both sample sizes the comparison between the two calibrated forecasts favoured alignment. For a planner estimating demand around an interchange, the original aligned forecast provides both an initial estimate and a benchmark for deciding when to revise it.

\section{Related work}
\label{sec:related-work}

A transfer connects two services on a particular network. Its position within the passenger's journey provides a basis for comparing connections on networks with no routes or stops in common.

\subsection{Identifying transfers and locating second boardings}
\label{sec:related-transfers}

Two successive rides recorded on a fare card may be separated by a transfer or by an activity at the destination of the first journey. \citet{munizaga2012estimation} made this distinction when estimating the public transport OD matrix for Santiago. In London, \citet{gordon2013linked} linked successive rides into journeys using inferred boarding and alighting locations. When two rides form a single journey, the second boarding marks an intermediate stop. When they form separate journeys, the same boarding marks a new origin.

A passenger travelling between a given pair of stops may have several ways to make the connection. The transit assignment model of \citet{cortes2023recursive} represents the choices of where to board, alight and transfer as successive decisions on the Santiago network. The location of the chosen connection can be difficult to infer from proximity alone. Passengers transferring from bus to rail in Nanjing, for example, often passed up the nearest station \citep{chen2022station}.

One way to compare these choices across OD pairs is to locate the transfer relative to both endpoints. In Brisbane, \citet{chia2020transfer} used transfer frequencies in a grid of standardised OD coordinates to construct the transfer component of an accessibility index. \citet{chia2020mode} examined how mode choice varied with the position of the transfer within a journey. For Xi'an, \citet{li2027transfer} fitted a Gaussian mixture and used the ellipse of its dominant component to describe the spatial pattern. These studies pool journeys across OD pairs within a city. A planner wishing to use the resulting distribution elsewhere must decide which of its features to carry over.

\subsection{Transferring travel models across networks}
\label{sec:related-networks}

A model specification may carry over to another network even when its parameter estimates change. \citet{bekhor2009transferability} examined these two aspects of transferability separately for route choice. The comparison of metro transfers in London and Santiago by \citet{raveau2014comparison} illustrates why the distinction matters. Passengers in the two cities valued some aspects of a transfer similarly but differed in the costs they attached to ascending and descending transfers.

How well do estimates from one network predict choices on another? In their review, \citet{sikder2013spatial} distinguish the method of transfer from the test of its predictive performance. \citet{dixit2024validation} tested whether a route choice model estimated in Amsterdam before a new metro line opened could predict choices after it opened. \citet{kavta2024spatial} used mode choice models for shared electric mobility hubs in Amsterdam to predict choices in Manchester.

For a distribution of transfer locations, the specification determines which journeys can share an estimate. A city can borrow the rule that a distribution turns with the OD line and estimate locally where along that line passengers tend to change buses. Whether the rule itself is useful depends on how the network constrains the position of a transfer.

\subsection{Journey bearing and the spatial distribution of transfers}
\label{sec:related-bearing}

How closely a passenger follows a direct route can tell us more about the lateral position of a transfer than about its position along the journey. \citet{raveau2011topological} examined the role of route directness in the Santiago Metro, both in geographic space and on the network map. For any intermediate stop, the sum of its straight-line distances to the two endpoints is a lower bound on the distance travelled via that stop. Every point on the OD segment gives the same sum. Allowing a small detour expands this segment into a narrow elliptical region with the endpoints as foci. Stops near either end of the journey can satisfy the same limit on detour.

How does the width of this region vary with OD distance? For car trips, \citet{lima2016routing} found that the eccentricity of the ellipse enclosing each recorded path varied little with the distance between its endpoints. In the Minneapolis--St.~Paul region, \citet{huang2015circuity} found higher transit circuity, the ratio of network distance to straight-line distance, for shorter trips. These measures describe the spatial extent and length of a path. Even within a given ellipse, boardings may cluster tightly around the OD line or spread across much of its width.

Statistical shape analysis provides a way to separate orientation from scale. With the origin and destination as the two landmarks defining a baseline, the fully scaled OTD coordinates of the second boarding are the Bookstein coordinates described by \citet[Sec.~2.4]{dryden2016shape}. After we centre each journey on its OD midpoint and turn it to a common bearing, the coordinates measure displacements along and across the OD line in kilometres. Dividing both by OD distance expresses them as fractions of that distance. At a given distance the two descriptions contain the same information. A Gaussian mixture fitted across distances, however, may approximate the distribution more closely in one set of coordinates than in the other.

Rotating all three points together leaves their relative coordinates unchanged. Pooling observations from different journeys raises a statistical question. At a given OD distance, does the distribution of aligned locations stay the same across bearings? If so, the geographic distribution about the midpoint turns through the same angle as the journey. This property is rotation equivariance.

In their analysis of averaging over transformations, \citet{chen2020group} show how exact symmetry can yield a reduction in variance and how departures from symmetry can introduce bias. For linear regression with isotropic Gaussian inputs, \citet{elesedy2021equivariant} quantify the gain in predictive accuracy from imposing a symmetry of the regression function. For transfer locations, the information lost through pooling has a direct interpretation under log loss. Suppose the target distribution is known and OD distance is given. The reduction in expected log loss from also using bearing to predict the aligned location equals the conditional mutual information between bearing and location given distance \citep[Ch.~2]{cover2006elements}.

Rotation equivariance within each city still allows the distribution of aligned locations at a given distance to differ between cities. The cities can also differ in their mix of journeys. For example, outward and return journeys along a corridor can cancel in the mean direction vector while reinforcing the same axis. This is the distinction between directional and axial data \citep{mardia1972directional}. A change in the distribution of inputs with the conditional distribution of outcomes held fixed is known as covariate shift \citep{sugiyama2007shift}. Reweighting journeys by their endpoints alone isolates this change in composition. Local observations can then reveal whether passengers on comparable journeys also differ in where they change buses.

\subsection{Updating a transferred distribution with local observations}
\label{sec:related-updates}

Local observations can be used to estimate a travel model afresh or to revise estimates obtained elsewhere. \citet{atherton1976updating} studied how a commuting mode choice model estimated in Washington, DC, could be updated for New Bedford, Massachusetts. Using surveys from the Helsinki and Turku regions, \citet{karasmaa2007transfer} compared methods of transferring mode and destination choice models across a range of local sample sizes.

For a spatial forecast, observations from different parts of a city can be compared by where they fall within their respective predictive distributions. \citet{graziani2021recalibration} use the probability integral transform of past observations to recalibrate scalar forecasts. The transformation of \citet{rosenblatt1952transformation} assigns probability ranks to successive coordinates of a multivariate observation. In the aligned frame, the first rank gives the cumulative probability up to the observed position along the OD line. The second gives the cumulative probability of the lateral displacement conditional on that position. A second rank below one half places the passenger to the right of the predicted conditional median when facing the destination.

If most local boardings fall on that side of the median, the city has reason to consider shifting probability in that direction. How much that adjustment helps is a question of predictive accuracy. In a simulation by \citet{gneiting2007calibration}, two forecasts satisfied the same criterion for probabilistic calibration yet differed in their average logarithmic scores. Scoring the original and revised forecasts on later journeys measures what the city gains from the adjustment.

Two cities can exhibit similar overall patterns of transfers along the OD line even when the patterns differ by bearing. Such a resemblance leaves the predictive value of alignment unresolved. When both forecasts use the same OD information, under what conditions does pooling across bearings lower log loss in a new city relative to learning how the distribution varies with bearing? A city that already has a forecast faces a further question. At what local sample sizes does revising the transferred distribution improve on using it unchanged? We examine both questions using the same second boardings on the target network.

\section{Prediction setting and data}
\label{sec:prediction-data}

\subsection{Transfer location and unit of observation}
\label{sec:transfer-location}

Each observation is a bus journey with two legs and one transfer. Given the first boarding location $\mathbf O$ and the final alighting location $\mathbf D$, we predict the distribution of the second boarding location $\mathbf T$. If the passenger walks between stops, $\mathbf T$ is the stop reached on foot. For each evaluation journey, we withhold $\mathbf T$ and score both forecasts at its recorded location. Each journey has equal weight in the main comparison.

For Xi'an, we use the single-transfer journeys prepared by \citet{li2027transfer}. In Santiago, the journey and stage tables published by the transport authority\footnote{Directorio de Transporte P\'ublico Metropolitano (DTPM), \href{https://www.dtpm.cl/index.php/documentos/matrices-de-viaje}{\textit{Matrices de Viaje}}.} identify successive legs of the same journey. We select journeys with two ordered bus legs. In the Salvador Urban Network Transportation (SUNT) dataset \citep{ferreira2025sunt}, we pair consecutive bus legs on the same card when the second boarding carries a fare integration flag. We retain isolated pairs and check that the recorded next boarding agrees with the second leg in stop, route and time.

Both datasets provide inferred alighting locations. We apply the distance and time limits used in Xi'an \citep{li2027transfer} to the candidate pairs in Santiago and Salvador. The first alighting stop and the second boarding stop must be at most 500~m apart in a straight line. The interval from alighting to boarding must be 0--15~min at the same stop or 0--30~min at different stops.

\subsection{Study areas, observation windows and sample}
\label{sec:study-sample}

\begin{figure}[pos=htbp]
    \centering
    \includegraphics[width=\linewidth]{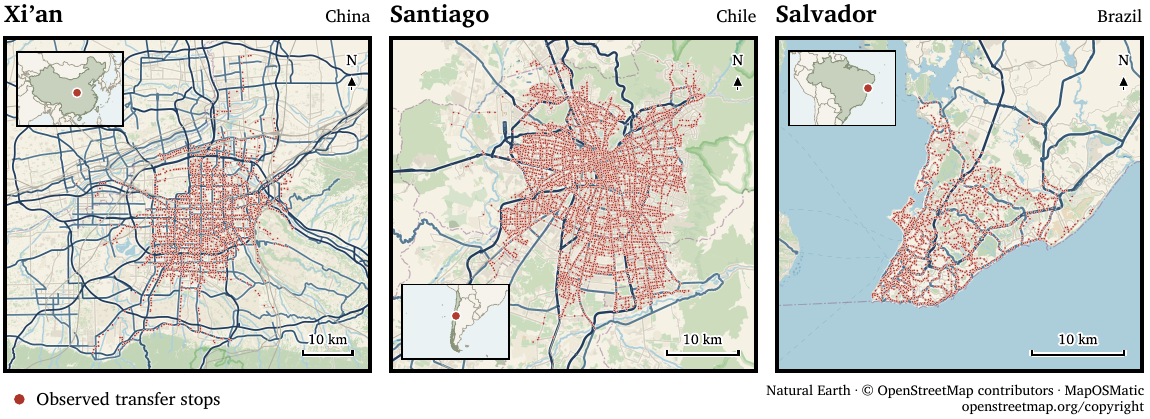}
    \caption{Study areas and observed bus transfer stops. We plot one dot per stop at the recorded location nearest its coordinate-wise median. Insets locate each city within its country. Scale bars represent 10~km.}
    \label{fig:study-areas}
\end{figure}

Fig.~\ref{fig:study-areas} maps the second boarding stops in the main sample. In Xi'an and Santiago, the stops line corridors radiating from the city centre. In Salvador, they follow the coast and extend inland. We measure easting and northing in kilometres and compare the two predictive densities per square kilometre at each journey's recorded $\mathbf T$.

Of $4{,}121{,}815$ journeys with positive straight-line OD distance $L$, we retain $3{,}942{,}562$ with $1\leq L<20$~km for the main analysis. We treat $L$ as a continuous variable. Table~\ref{tab:sample} lists the three seven-day windows for each city. Pooling the first two windows within each city gives $2{,}648{,}329$ historical journeys across the three cities. We reserve the final week in each city for evaluation, a total of $1{,}294{,}233$ journeys.

\begin{table}[pos=htbp]
    \caption{Observation windows and numbers of single-transfer bus journeys by city.}
    \label{tab:sample}
    \centering
    \begin{tabular*}{\linewidth}{@{\extracolsep{\fill}}lcccrrr@{}}
        \toprule
        & \multicolumn{3}{c}{Observation windows} & \multicolumn{3}{c}{Journeys} \\
        \cmidrule(lr){2-4}\cmidrule(lr){5-7}
        City & History I & History II & Evaluation & History & Evaluation & Total \\
        \midrule
        Xi'an    & 7--13 May 2023  & 15--21 May 2023 & 22--28 May 2023 & 1,306,683 & 655,199 & 1,961,882 \\
        Santiago & 21--27 Apr 2025 & 8--14 Nov 2025  & 11--17 Apr 2026 &   852,858 & 404,093 & 1,256,951 \\
        Salvador & 15--21 Jun 2024 & 15--21 Jan 2025 & 24--30 Jan 2025 &   488,788 & 234,941 &   723,729 \\
        \midrule
        Total & & & & 2,648,329 & 1,294,233 & 3,942,562 \\
        \bottomrule
    \end{tabular*}
\end{table}

\subsection{Information available for prediction}
\label{sec:prediction-information}

Each city in turn serves as the target. Initially, only the endpoints of its journeys are known. The two source cities supply the transfer locations for estimating the distribution. We select the model settings by how well each source predicts the other, giving the two directions equal weight.

We use local transfer records in two comparisons. First, we hold the number of training journeys fixed and vary whether they come from the target city or the two source cities. Second, we retain the full histories of both source cities and use successive local observations to calibrate the forecast. We compare each update with the initial forecast on the same evaluation journeys.

\section{Cross-city prediction in OTD space}
\label{sec:otd-prediction}

\subsection{Directed OTD coordinates and geographic probabilities}
\label{sec:otd-coordinates}

For the single-transfer journeys defined in Section~\ref{sec:transfer-location}, the origin--transfer--destination (OTD) triple is $(\mathbf O,\mathbf T,\mathbf D)$. Given the endpoints, the probability that the passenger boards the second bus in a map region $B$ is
\begin{equation}
    P_c(B\mid\mathbf O,\mathbf D)
    =\Pr_c(\mathbf T\in B\mid\mathbf O,\mathbf D).
    \label{eq:map-probability}
\end{equation}

\begin{figure}[pos=htbp]
    \centering
    \includegraphics[width=\linewidth]{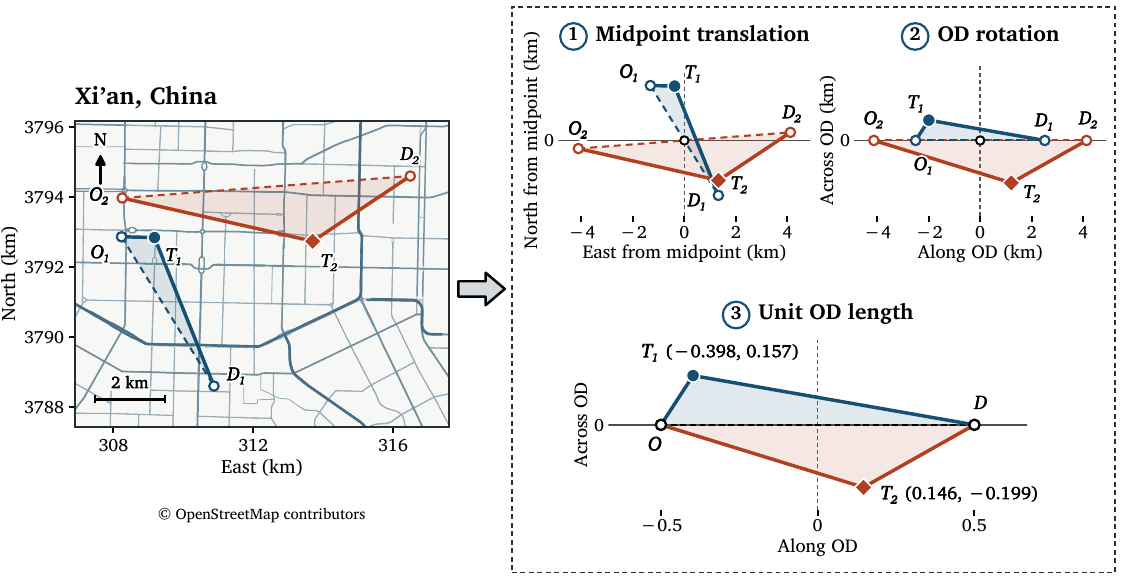}
    \caption{Directed OTD coordinates for two bus journeys in Xi'an. The filled circle and diamond mark the second boardings. Translating to the midpoint, rotating into the direction of travel and scaling to unit OD length bring the two pairs of endpoints together.}
    \label{fig:otd-axes}
\end{figure}

The journeys in Fig.~\ref{fig:otd-axes} differ in location, bearing and length. We centre each on its OD midpoint $\mathbf m=(\mathbf O+\mathbf D)/2$. The east and north components of the OD vector determine its length $L>0$ and bearing $\Phi$, measured anticlockwise from east,
\begin{equation}
    \mathbf D-\mathbf O=L(\cos\Phi,\sin\Phi)^\top .
    \label{eq:od-geometry}
\end{equation}
Translation leaves the geographic axes unchanged and locates the transfer relative to the midpoint,
\begin{equation}
    \mathbf V=\mathbf T-\mathbf m .
    \label{eq:midpoint-displacement}
\end{equation}
Writing $R_\phi$ for an anticlockwise rotation through $\phi$, we turn the OD vector onto the positive horizontal axis,
\begin{equation}
    \mathbf H=R_{-\Phi}\mathbf V .
    \label{eq:aligned-displacement}
\end{equation}
The components of $\mathbf H$ give the along- and cross-OD displacements in kilometres. Scaling by journey length gives the dimensionless coordinates $\mathbf Z=(\xi,y)^\top$,
\begin{equation}
    \mathbf Z=\mathbf H/L .
    \label{eq:otd-transform}
\end{equation}
The endpoints lie at $(-1/2,0)$ and $(1/2,0)$. In the direction of travel, the first transfer in Fig.~\ref{fig:otd-axes} lies to the left of the OD line ($y>0$) and the second to the right ($y<0$).

To locate a predicted transfer on the target city's map, we reverse these steps for its OD pair,
\begin{equation}
    \mathbf T=\mathbf m+LR_\Phi\mathbf Z .
    \label{eq:inverse-otd}
\end{equation}
For forecast $j$, let $\widehat q_j$ be the density conditional on $\mathbf c_j$ after rotation by $-\theta_j$ and scaling by a length $h_j>0$ in kilometres. Rotation preserves area, so a unit square in this frame covers $h_j^2$ square kilometres. The map density is
\begin{equation}
    \widehat f_j(\mathbf t\mid\mathbf O,\mathbf D)
    =h_j^{-2}\widehat q_j\!\left(
      \frac{R_{-\theta_j}(\mathbf t-\mathbf m)}{h_j}\,\middle|\,\mathbf c_j\right).
    \label{eq:map-density}
\end{equation}
Integrating over the same region $B$ gives the forecast of the probability in Eq.~\eqref{eq:map-probability},
\begin{equation}
    \widehat P_j(B\mid\mathbf O,\mathbf D)
    =\int_B\widehat f_j(\mathbf t\mid\mathbf O,\mathbf D)\,d\mathbf t .
    \label{eq:forecast-probability}
\end{equation}

\subsection{How the forecasts use bearing}
\label{sec:forecast-bearing}

Consider the eastbound and northbound journeys in Section~\ref{sec:introduction}. They share an OD midpoint and distance. All five forecasts condition on continuous log distance $r=\log(L/L_0)$, where $L_0=\sqrt{20}\,\mathrm{km}$ is the geometric mean of the sample distance limits.

M1 models $\mathbf V/L_0$ given $r$ and gives both journeys the same map density. M2 also conditions on $(\cos\Phi,\sin\Phi)$ and learns how the density varies with bearing. M3 models $\mathbf H/L_0$ given $r$ and pools transfers across bearings. On the map, its forecast for the northbound journey is a quarter turn from its forecast for the eastbound journey. M2 and M3 thus use the same OD information in different ways.

M4 adds the final step in Fig.~\ref{fig:otd-axes} by replacing $\mathbf H/L_0$ with $\mathbf H/L$. At a given $L$ either response determines the other. Comparing M3 and M4 isolates the effect of scaling on the fitted forecasts. M5 retains $\mathbf H/L_0$ and conditions on $(r,\cos\Phi,\sin\Phi)$ to capture any bearing dependence that remains after alignment.

We evaluate each forecast at the observed second boarding using the logarithmic score \citep{gneiting2007scoring}. With all densities expressed per square kilometre, the expected log loss of forecast $j$ in target city $t$ is
\begin{equation}
    \mathcal L_j=-\mathbb E_t\!\left[\log\widehat f_j(\mathbf T\mid\mathbf O,\mathbf D)\right].
    \label{eq:expected-log-loss}
\end{equation}
For a particular journey, the reduction in loss on moving from forecast $i$ to forecast $j$ is
\begin{equation}
    g_{ij}=\log\frac{\widehat f_j(\mathbf T\mid\mathbf O,\mathbf D)}
                         {\widehat f_i(\mathbf T\mid\mathbf O,\mathbf D)} .
    \label{eq:journey-gain}
\end{equation}
The average of these paired log ratios estimates the expected gain in nats per journey,
\begin{equation}
    G_{ij}=\mathbb E_t[g_{ij}]=\mathcal L_i-\mathcal L_j .
    \label{eq:paired-gains}
\end{equation}
Positive values favour $j$. Scoring the three forecasts on the same journeys with the same weights gives
\begin{equation}
    G_{13}=G_{12}+G_{23}.
    \label{eq:gain-decomposition}
\end{equation}
The first term measures the gain from learning a response to bearing in geographic coordinates. Our main comparison, $G_{23}$, asks whether alignment brings a further gain when both forecasts use bearing.

\subsection{When does OD alignment improve cross-city prediction of bus transfer locations?}
\label{sec:alignment-loss}

Transfers can cluster along the OD line in two cities even if most journeys run east--west in one and north--south in the other. How much can alignment help in this case? We begin with M1, which omits bearing, and then turn to M2, which learns its effect.

Write $P_c^V(\cdot\mid L)$ for the distribution of geographic displacement at a given length, $P_s^V$ for the equal mixture of the two source distributions and $p$ for the corresponding densities. For the first comparison, assume that the target length distribution is absolutely continuous with respect to each source length distribution. We assume throughout that the relevant densities exist and the entropies and divergences are finite.

\begin{proposition}[A shared distribution of aligned transfers]\phantomsection\label{prop:sharing}
Suppose that in each city, for almost every length and bearing in its support,
\begin{equation}
    \Pr_c(\mathbf H\in d\mathbf h\mid L=\ell,\Phi=\phi)=\mathsf P_\ell(d\mathbf h).
    \label{eq:shared-law}
\end{equation}
The common distribution may vary with $\ell$. If M1 and M3 recover their respective source distributions exactly, the gain over M1 is
\begin{equation}
    G_{13}^{*}=I_t(\mathbf V;\Phi\mid L)
    +\mathbb E_{t,L}D_{\mathrm{KL}}\!\left(P_t^V(\cdot\mid L)\,\Vert\,P_s^V(\cdot\mid L)\right)\geq0 .
    \label{eq:oracle-gain}
\end{equation}
\end{proposition}

Under Eq.~\eqref{eq:shared-law}, rotating $\mathsf P_L$ back through $\Phi$ recovers the target distribution of $\mathbf V$ given $(L,\Phi)$. M1 averages over source bearings. To separate these effects, we use the chain rule for relative entropy \citep[Ch.~2]{cover2006elements}. Inserting the target density given length into the log ratio yields
\begin{equation}
    \log\frac{p_t^V(\mathbf V\mid L,\Phi)}{p_s^V(\mathbf V\mid L)}
    =\log\frac{p_t^V(\mathbf V\mid L,\Phi)}{p_t^V(\mathbf V\mid L)}
    +\log\frac{p_t^V(\mathbf V\mid L)}{p_s^V(\mathbf V\mid L)} .
    \label{eq:oracle-log-ratio}
\end{equation}
Taking expectations gives Eq.~\eqref{eq:oracle-gain}. The conditional mutual information $I_t$ measures what bearing reveals about displacement within the target city. The divergence $D_{\mathrm{KL}}$ measures how much the target and source distributions differ at a given length. When cities share a bearing-independent distribution of $\mathbf V$ at each length, exchanging the two frames gives $G_{13}^{*}\leq0$.

Which differences in bearing matter for transfers? For integer $k\geq1$ let $m_{c,k}(L)=\mathbb E_c[e^{\mathrm i k\Phi}\mid L]$ and let $m_{s,k}$ be the mean of the two source moments. The first harmonic distinguishes opposite directions. The second treats them as one axis. At each length the mean squared distance of the target bearing feature from its source mean is
\begin{equation}
    \Delta_k(L)=1-|m_{t,k}(L)|^2+|m_{t,k}(L)-m_{s,k}(L)|^2 .
    \label{eq:bearing-dispersion}
\end{equation}
The terms capture dispersion within the target and the difference between cities, respectively. Let $w_k(L)$ be the mean of $e^{\mathrm i k\arg\mathbf H}$ under $\mathsf P_L$, with the feature set to zero at the origin. Rotation gives a difference of $w_k(L)(e^{\mathrm i k\Phi}-m_{s,k}(L))$ between the geographic moments of the two forecasts. Its modulus is bounded by twice their total variation distance. In Appendix~\ref{app:sharing} we apply Pinsker's inequality \citep[Theorem~7.10]{polyanskiy2025information} and average over target journeys to obtain
\begin{equation}
    G_{13}^{*}\geq\tfrac12\mathbb E_{t,L}\!\left[|w_k(L)|^2\Delta_k(L)\right].
    \label{eq:harmonic-bound}
\end{equation}
Thus, for $k=2$, a difference in prevailing OD axes contributes to the bound only where transfers have a preferred axis.

For the comparison of M2 and M3, the aligned law may vary by city and bearing. We express both forecasts in aligned kilometres. For M2 the mean Kullback--Leibler divergence from the target law to the fitted distribution is
\begin{equation}
    \mathcal K_2=\mathbb E_{t,L,\Phi}D_{\mathrm{KL}}\!\left(
       P_t^H(\cdot\mid L,\Phi)\,\Vert\,\widehat P_2^H(\cdot\mid L,\Phi)\right).
    \label{eq:geographic-fit}
\end{equation}
M3 pools bearings at each length. Its corresponding discrepancy is
\begin{equation}
    \mathcal K_3=\mathbb E_{t,L}D_{\mathrm{KL}}\!\left(
       P_t^H(\cdot\mid L)\,\Vert\,\widehat P_3^H(\cdot\mid L)\right).
    \label{eq:aligned-fit}
\end{equation}

\begin{proposition}[Alignment with the same OD information]\phantomsection\label{prop:alignment}
For given fits, the reduction in expected log loss from M2 to M3 is
\begin{equation}
    G_{23}=\mathcal K_2-\mathcal K_3-I_t(\mathbf H;\Phi\mid L).
    \label{eq:alignment-gain}
\end{equation}
The criterion for improvement is
\begin{equation}
    G_{23}>0 \quad\Longleftrightarrow\quad \mathcal K_2-\mathcal K_3>I_t(\mathbf H;\Phi\mid L).
    \label{eq:alignment-condition}
\end{equation}
\end{proposition}

Translation and rotation preserve area. In aligned kilometres each expected log loss equals the target conditional differential entropy plus its corresponding divergence. The difference between the entropies given $(L,\Phi)$ and $L$ is $-I_t(\mathbf H;\Phi\mid L)$, yielding Eq.~\eqref{eq:alignment-gain}. Appendix~\ref{app:alignment} gives the proof and derives the orientation criterion below.

Pooling across bearings helps when the saving in approximation and transfer error exceeds the information that bearing still carries about aligned location at a given length. If M2 recovers the target conditional density, $\mathcal K_2=0$ and M3 can at best tie.

\begin{figure}[pos=htbp]
    \centering
    \includegraphics[width=\linewidth]{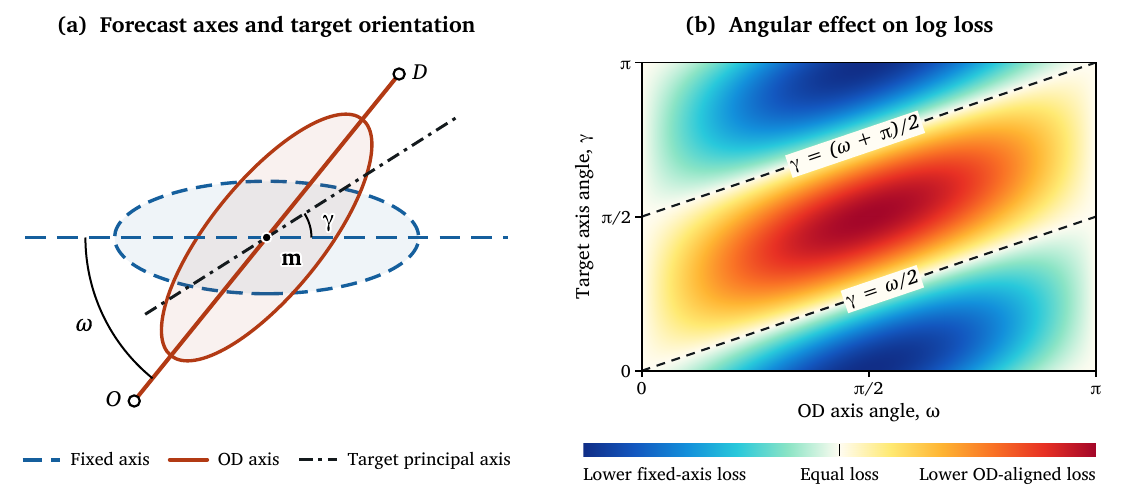}
    \caption{Effect of forecast orientation on expected log loss. (a) The fixed and OD-aligned ellipses have the same centre and principal variances. The dash-dotted line marks the principal axis of the target second moment about the OD midpoint. (b) Colour represents $\sin\omega\sin(2\gamma-\omega)$ in Eq.~\eqref{eq:ellipse-gain}. Warm colours favour the OD axis, cool colours favour the fixed axis and dashed lines mark equal loss.}
    \label{fig:orientation-loss}
\end{figure}

Fig.~\ref{fig:orientation-loss}a shows how the sign can change for two Gaussian forecasts centred at the same OD midpoint with principal variances $a>b>0$. At $(L,\Phi)=(\ell,\phi)$ let $\omega$ be the angle from the fixed major axis to the OD axis. Let $\gamma$ be the angle from the same reference to the leading eigenvector of $\mathbb E_t[\mathbf V\mathbf V^\top\mid L=\ell,\Phi=\phi]$, with eigenvalues $s_1\geq s_2$. This second moment about the midpoint includes any displacement of the mean.

The expected squared displacement along an axis at angle $\alpha$ is $s_1\cos^2(\gamma-\alpha)+s_2\sin^2(\gamma-\alpha)$. The log determinants cancel. Evaluating the quadratic terms at $0$ and $\omega$ gives the fixed-axis loss minus the aligned loss,
\begin{equation}
    G_{\mathrm{ell}}(\ell,\phi)=
    \tfrac12(b^{-1}-a^{-1})(s_1-s_2)
    \left[\sin^2\gamma-\sin^2(\gamma-\omega)\right].
    \label{eq:ellipse-gain}
\end{equation}
The angular factor in brackets equals $\sin\omega\sin(2\gamma-\omega)$. With axes measured modulo $\pi$, the two bisectors in Fig.~\ref{fig:orientation-loss}b delimit the region where alignment helps. For $s_1>s_2$ and $0<\omega<\pi$,
\begin{equation}
    G_{\mathrm{ell}}(\ell,\phi)>0
    \quad\Longleftrightarrow\quad
    \frac{\omega}{2}<\gamma<\frac{\omega+\pi}{2}.
    \label{eq:ellipse-criterion}
\end{equation}
The forecast whose major axis is closer to the target principal axis gives the lower loss. The losses coincide on the bisectors, when the two forecast axes coincide or when $s_1=s_2$.

\subsection{Source estimation and local calibration}
\label{sec:source-calibration}

In each source city we model the joint distribution of the response and the conditioning variables by a Gaussian mixture with $K$ components and full covariance matrices \citep[Ch.~3]{mclachlan2009finite}. Dividing the joint density by the marginal density of the conditioning variables gives a conditional density for each city. For each target OD pair, we average these two densities before taking logarithms,
\begin{equation}
    \widehat q_{j,0}=\tfrac12\bigl(\widehat q_j^{(1)}+\widehat q_j^{(2)}\bigr).
    \label{eq:source-forecast}
\end{equation}
We choose $K$ separately for each model to minimise the mean log loss when each source predicts the other (Appendix~\ref{app:mixtures}).

Bearing can also affect the mixture weights alone. M2c uses the geographic response of M1 and M5c the aligned response of M3. Let $\tau_{ik}$ be the posterior probability of component $k$ given source journey $i$'s transfer location and length. The mean angular similarity of a new bearing $\phi$ to bearings in component $k$ is
\begin{equation}
    a_k(\phi)=\frac{\sum_i\tau_{ik}\cos^{2p}((\phi-\Phi_i)/2)}{\sum_i\tau_{ik}} .
    \label{eq:bearing-weight}
\end{equation}
Multiplying the length-specific component probabilities $\pi_k(r)$ by this factor and normalising gives
\begin{equation}
    \pi_k(r,\phi)=\frac{\pi_k(r)a_k(\phi)}{\sum_{l=1}^K\pi_l(r)a_l(\phi)} .
    \label{eq:circular-weights}
\end{equation}
At $p=0$ the weights depend on length alone. Larger integer values favour similar bearings. We select $p$ and $K$ jointly by predicting from each source to the other.

To calibrate each forecast, we express local transfers as sequential conditional ranks under the initial mixture \citep{rosenblatt1952transformation}. For a response $(x_1,x_2)$, the ranks are $u_1=Q_1(x_1\mid\mathbf c_j)$ and $u_2=Q_2(x_2\mid x_1,\mathbf c_j)$, where $Q_1$ and $Q_2$ are the marginal and conditional distribution functions from Eq.~\eqref{eq:source-forecast}. M2 takes easting before northing and M3 takes the along-OD coordinate before the signed cross-OD coordinate.

For a journey at log distance $r$, the weight $\eta_i(r)=\exp[-\lambda(r-r_i)^2]$ favours local observations of similar length. To smooth the ranks on $[0,1]$, we combine boundary reflection \citep{schuster1985support} with the circular Poisson kernel \citep{chaubey2018smooth}. The resulting kernel with width $d$ is
\begin{equation}
    k_d(u,v)=\sum_{\sigma\in\{-1,1\}}
    \frac{d}{1+d^2-(1-d^2)\cos\bigl(\pi(u+\sigma v)\bigr)},\qquad 0<d\leq1 .
    \label{eq:rank-kernel}
\end{equation}
Under the initial forecast each rank is uniform. With weight $\kappa>0$ on this uniform density, the correction for rank $k\in\{1,2\}$ after $n$ local journeys is
\begin{equation}
    \psi_{k,n}(u\mid r)=
       \frac{\kappa+\sum_{i=1}^n\eta_i(r)\,k_d(u,u_{ki})}
            {\kappa+\sum_{i=1}^n\eta_i(r)} .
    \label{eq:rank-factor}
\end{equation}
The correction increases density where local ranks concentrate. Applying both corrections gives
\begin{equation}
    \widehat q_{j,n}(\mathbf x\mid\mathbf c_j)=
       \widehat q_{j,0}(\mathbf x\mid\mathbf c_j)
       \prod_{k=1}^2\psi_{k,n}(u_k\mid r).
    \label{eq:rank-update}
\end{equation}
At $n=0$ both factors equal one. For every $n$, the two rank corrections preserve total probability on the map (Appendix~\ref{app:calibration}).

To choose $d$, $\lambda$ and $\kappa$, we use each source city in turn to predict journeys in the other. Following the sequential evaluation principle of \citet{dawid1984prequential}, we score each journey before using it to update the forecast. Both models then receive the same local journeys. Let $\mathcal L_j(n)$ be the expected log loss after $n$ observations. The gain from calibrating M3 is
\begin{equation}
    U_3(n)=\mathcal L_3(0)-\mathcal L_3(n).
    \label{eq:calibration-gains}
\end{equation}
The advantage of alignment after both forecasts have received the same observations is
\begin{equation}
    G_{23}(n)=\mathcal L_2(n)-\mathcal L_3(n).
    \label{eq:updated-gain}
\end{equation}
Thus $U_3(0)=0$, whereas $G_{23}(0)$ measures the initial advantage of alignment.

\subsection{Design of the four comparisons}
\label{sec:comparison-design}

\textit{Rotation and scale.} We examine how the share of transfers projected beyond either endpoint ($|\xi|>1/2$) and the mean perpendicular distance to the OD line ($L|y|$) vary with length. We estimate the elasticity of mean distance with respect to $L$ using a log link and controlling for the first two bearing harmonics. We compare the joint map scores of M1, M3 and M4 and the marginal scores of M1 and M3 along and across the OD line. We repeat the comparison with a common number of mixture components at each target. Keeping these counts fixed, we extend the source samples to all positive OD distances and score the refitted models first on the original target journeys and then on the expanded sample. This separates the effect of fitting over a wider range from that of changing the journeys being predicted.

To isolate orientation as in Fig.~\ref{fig:orientation-loss}, we smooth the along- and cross-OD second moments about the midpoint over length in each source city and average them across sources. Both ellipses use the resulting variances in their fitted order. One rotates with the OD pair. For the other, the target week's observed transfers give the single best fixed orientation, a retrospective benchmark (Appendix~\ref{app:coordinates}).

\textit{The same OD information.} We compare M2 and M3 before either has seen a local transfer. Since bearing predictors increase the parameter count per component, we first match candidate parameter counts and then allow a common component ceiling. M5 allows a response to bearing after alignment. M2c and M5c test whether the comparison with M3 depends on how this response is estimated.

\textit{The mix of journey bearings.} Can the bearing moments in Eq.~\eqref{eq:harmonic-bound} for $G_{13}^{*}$ also predict changes in $G_{23}$? We hold the forecasts and recorded transfers fixed and reweight journeys by their endpoints alone (Appendix~\ref{app:draws}). We regress the first two bearing harmonics on a common cubic basis in log distance, orthonormal over the target week. The target coefficient matrix differs from the mean source matrix by $\boldsymbol\delta$, with magnitude $d_0=\|\boldsymbol\delta\|_{\mathrm F}$.

We shift the target bearing moments along $\boldsymbol\delta$ while preserving the first three moments of log distance. To predict the resulting change in gain, we regress the paired log ratios from each source's final week on length, bearing and their interactions, giving each city equal weight. We apply the fitted relation to target OD pairs and compare predicted and observed changes under the same weights.

Two mixes of bearings can be equally far from the sources. To compare them, we shift the target moments in opposite directions perpendicular to $\boldsymbol\delta$, along the tangent to a common rotation of the bearing gap. The weights $1\pm s h_\perp$ have mean one and preserve the first six log-distance moments, keeping the basis orthonormal. Let $\rho d_0$ denote the shift at $s=1$, scaled to keep weights nonnegative. Orthogonality gives equal distances along the two paths,
\begin{equation}
    d_+(s)=d_-(s)=d_0\sqrt{1+\rho^2s^2},\qquad 0\leq s\leq1 .
    \label{eq:paired-paths}
\end{equation}
With bars denoting averages over the target week, the corresponding gains are
\begin{equation}
    \widehat G_{23}^{\,\pm}(s)=\bar g_{23}\pm s\,\overline{h_\perp g_{23}} .
    \label{eq:path-gains}
\end{equation}
The gains are symmetric by construction. We measure their separation and check whether their ordering persists after omitting each day in turn.

\textit{Training elsewhere and updating locally.} We train M2 and M3 on either $m$ from each source or $2m$ from the target. At totals of 50, 200, 1,000 and 5,000, we use a bivariate Cauchy kernel for location and a kernel in log distance. M2 also weights journeys by angular proximity. We choose the smoothing parameters for each training sample and repeat the local comparison with the source settings. For model $j$, the additional loss from training elsewhere is
\begin{equation}
    \Pi_j=\mathcal L_j^{\mathrm{out}}-\mathcal L_j^{\mathrm{in}} .
    \label{eq:training-penalty}
\end{equation}
The amount by which alignment narrows this loss gap is
\begin{equation}
    \Pi_2-\Pi_3=G_{23}^{\mathrm{out}}-G_{23}^{\mathrm{in}} .
    \label{eq:training-gap}
\end{equation}

A city that already has the full source histories faces a different choice. It can use its local observations to revise the transferred distribution or to estimate a distribution locally. We calibrate the full source mixtures one local journey at a time, up to 5,000. We track the gains in Eqs.~\eqref{eq:calibration-gains} and~\eqref{eq:updated-gain} and report the smallest $n$ from which the mean $U_3(n)$ stays positive through 5,000, together with the number of draws benefiting at that point. At each of the four local sample sizes above, we also compare calibrated M3 with all five kernel forecasts fitted to exactly the same local journeys. A separate comparison fits M2 and M3 as Gaussian mixtures to the entire target history (Appendix~\ref{app:mixtures}).

\subsection{Evaluation samples and uncertainty}
\label{sec:evaluation-uncertainty}

We score the first three comparisons and the mixtures fitted to the full local history on each city's complete evaluation week. To assess the influence of individual days, we compare daily means and omit each day in turn, giving the remaining journeys equal weight for the scores in Table~\ref{tab:bearing-controls}. For the two mixes in Fig.~\ref{fig:equal-discrepancy} we retain their respective weights and renormalise them over the remaining journeys.

For repeated training and calibration, we draw 16,384 journeys without replacement from each evaluation week and keep them fixed. Within each of 50 paired draws, the forecasts trained on a given set of cities use the same journeys in the same order. The standard deviation across draws describes the variation with the training sample. Dividing it by $\sqrt{50}$ gives the Monte Carlo standard error of the mean.

At $n=0$ the initial forecasts are identical across draws. The gain can still differ between the fixed sample and the full evaluation week. We estimate its sampling error from the paired log ratios in the sample, using the finite population correction for sampling without replacement.

\section{Case Study}
\label{sec:case-study}

For each city in turn, we use journeys from the other two to predict where passengers board their second bus. We begin with the spatial features the three cities share. We then ask how much alignment helps when both forecasts use bearing, whether a city's OD matrix can anticipate the gain and how the first local records change the choice of forecast.

\subsection{Transfer geometry across bearings and lengths}
\label{sec:case-geometry}

\begin{figure}[pos=htbp]
    \centering
    \includegraphics[width=\linewidth]{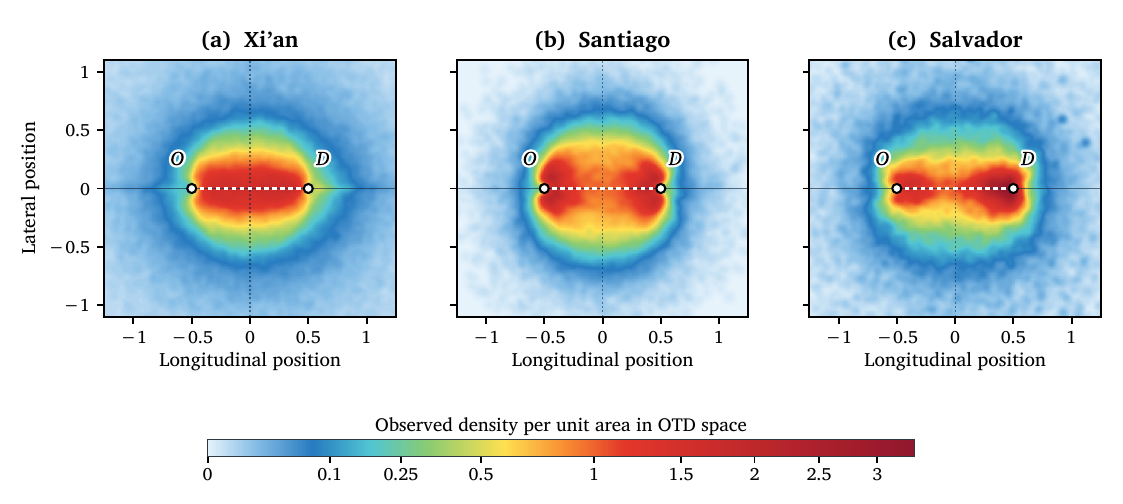}
    \caption{Observed transfer locations in (a) Xi'an, (b) Santiago and (c) Salvador. Each panel shows the smoothed density of second boardings in the directed OTD coordinates of Fig.~\ref{fig:otd-axes}, with the origin at O and the destination at D. The common square-root colour scale is labelled in density units.}
    \label{fig:observed-transfers}
\end{figure}

In all three cities, passengers tended to board the second bus close to the line joining their origin and destination (Fig.~\ref{fig:observed-transfers}). Where they boarded along that line differed markedly. In Xi'an the area of high density extended across the middle of the OD segment. Santiago had concentrations near both endpoints. In Salvador the highest density lay towards the destination.

Salvador illustrates why both coordinates matter when locating demand for connections. Its second boardings were closest to the OD line on average (1.082~km), yet 20.08\% projected beyond the origin or destination, the largest share in the three cities. A search confined to stops whose projections fall between the endpoints would miss one in five observed transfers there.

\begin{figure}[pos=htbp]
    \centering
    \includegraphics[width=\linewidth]{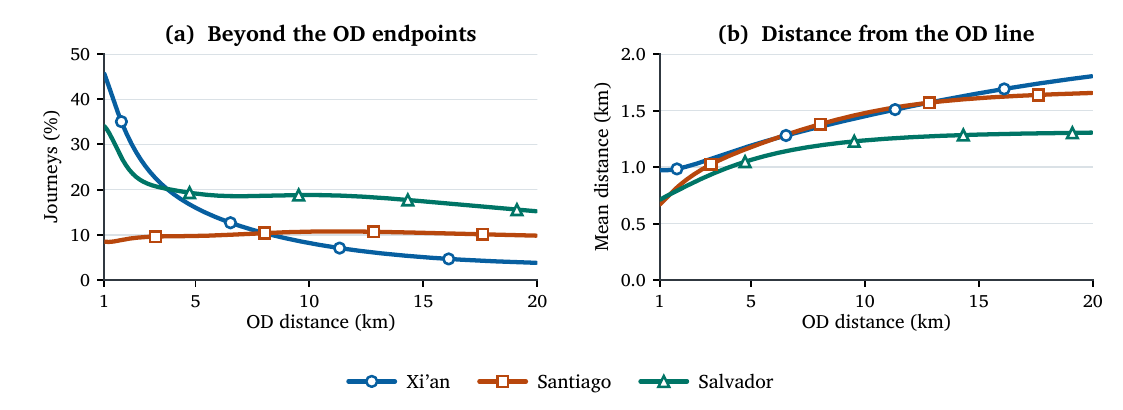}
    \caption{Transfer locations as a function of OD distance. (a) Share of journeys for which the second boarding projects beyond the origin or destination. (b) Mean perpendicular distance from the second boarding to the OD line. Both panels use the full evaluation week in each city, including locations outside the windows in Fig.~\ref{fig:observed-transfers}.}
    \label{fig:distance-profiles}
\end{figure}

Xi'an and Santiago had almost the same mean perpendicular distance, 1.265 and 1.277~km, respectively. The share projecting beyond the endpoints was 16.51\% in Xi'an and 10.00\% in Santiago. The difference was greatest for short journeys (Fig.~\ref{fig:distance-profiles}a). In Xi'an the fitted share fell from about 46\% at 1~km to 4\% near 20~km. In Santiago it stayed close to one in ten. Knowing the width of the band in which passengers change buses thus gives little indication of how far it should extend along the journey.

The most consistent gain from alignment came in predicting the lateral position of the second boarding. M3 reduced loss for the lateral coordinate on all seven evaluation days in each city relative to M1, which predicts displacement from the midpoint using OD distance alone (Table~\ref{tab:spatial-gains}). Along the OD line, alignment helped in Santiago and Salvador but raised loss every day in Xi'an. Even in Xi'an, where longitudinal loss rose by 0.03266 nats per journey, joint loss fell by 0.10080. The joint score also reflects how the two coordinates vary together.

\begin{table}[pos=htbp]
    \caption{Map log loss and gains from changes in the spatial representation of transfer locations.}
    \label{tab:spatial-gains}
    \centering
    \begin{tabular*}{\linewidth}{@{\extracolsep{\fill}}lrrrrrr@{}}
        \toprule
        & M3 loss & \multicolumn{3}{c}{Gain from M1 to M3} & Scaling & Orientation \\
        \cmidrule(lr){3-5}
        Target city & $\widehat{\mathcal L}_3$ & Joint $G_{13}$ & Along OD & Across OD & $G_{34}$ & $G_{\mathrm{ell}}$ \\
        \midrule
        Xi'an & $4.18849$ & {\boldmath$+0.10080$} & $-0.03266$ & $+0.10629$ & $-0.01359$ & $+0.13081$ \\
        Santiago & $3.95896$ & {\boldmath$+0.24933$} & $+0.12310$ & $+0.10669$ & $+0.00627$ & $+0.33067$ \\
        Salvador & $3.92701$ & {\boldmath$+0.27380$} & $+0.15728$ & $+0.12230$ & $-0.00742$ & $+0.11137$ \\
        \bottomrule
    \end{tabular*}
    \par\smallskip
    \begin{minipage}{\linewidth}
        \footnotesize
        \textit{Note.} Entries are means over the full evaluation week in nats per journey. Positive gains indicate a reduction in loss. Bold figures give the joint gain. Along and across refer to the two marginal densities in common OD coordinates. The last column compares the best single fixed orientation chosen retrospectively for the target week with the OD orientation at the same fitted variances.
    \end{minipage}
\end{table}

To isolate the contribution of orientation, we compared two elliptical forecasts of the same size and shape at each OD distance (Fig.~\ref{fig:orientation-loss}, Table~\ref{tab:spatial-gains}). The ellipse that turned with the journey had lower mean loss in all three cities, even when the fixed orientation was chosen retrospectively to fit the target week. The gain was largest in Santiago, at 0.33067 nats per journey. In this city a common orientation was useful even though the two main concentrations of boardings lay near opposite ends of the journey.

Mean perpendicular distance grew more slowly than OD distance (Fig.~\ref{fig:distance-profiles}b). At a given bearing, doubling OD distance increased the fitted mean perpendicular distance by 24\% in Xi'an, 29\% in Santiago and 25\% in Salvador. The models with estimated elasticities of 0.305, 0.366 and 0.326, respectively, predicted mean distance more accurately than the model with unit elasticity on every evaluation day. Scaling both coordinates by OD distance improved on M3 only in Santiago under the main specification ($G_{34}$ in Table~\ref{tab:spatial-gains}).

The gain from scaling depended on how the mixture represented journeys of different lengths. Holding the number of components fixed across M1, M3 and M4 gave alignment gains of 0.04329 in Xi'an, 0.24980 in Santiago and 0.23278 in Salvador. In Salvador, however, the scaling gain changed from $-0.00742$ with separate component selection to $+0.03067$ with four components throughout. Keeping the component counts fixed, we extended estimation and evaluation to all positive OD distances. Scaling then raised loss by 0.00641 in Xi'an, 0.13083 in Santiago and 0.06207 in Salvador.

Santiago helps separate the effect of refitting from that of changing the journeys being predicted. Refitting over the wider range took the scaling gain from $+0.00627$ to $-0.12188$ on the original evaluation journeys. Adding the remaining journeys reduced the gain by a further 0.00895. Most of the change thus arose in fitting the distribution across lengths. The gain from alignment over M1 remained positive throughout. How much of this gain remains when the geographic forecast also uses bearing?

\subsection{Gains when both forecasts use bearing}
\label{sec:case-bearing}

M2 learns how the distribution of transfers varies with bearing. M3 uses the same endpoints to turn a shared distribution to the bearing of each journey. Before any local transfers were observed, M3 reduced mean log loss relative to M2 by 0.09081 nats per journey in Xi'an, 0.64371 in Santiago and 0.26293 in Salvador (Table~\ref{tab:bearing-controls}, panel A).

\begin{table}[pos=htbp]
    \caption{Gains from alignment under alternative ways of using journey bearing.}
    \label{tab:bearing-controls}
    \centering
    \begin{tabular*}{\linewidth}{@{\extracolsep{\fill}}lrrrrrrr@{}}
        \toprule
        & \multicolumn{2}{c}{A. Matched budgets} & \multicolumn{2}{c}{B. Common limit} & \multicolumn{3}{c}{C. Circular weights} \\
        \cmidrule(lr){2-3}\cmidrule(lr){4-5}\cmidrule(l){6-8}
        Target city & $G_{12}$ & $G_{23}$ & $G_{23}$ & $G_{25}$ & $G_{1,2\mathrm{c}}$ & $G_{2\mathrm{c},3}$ & $G_{3,5\mathrm{c}}$ \\
        \midrule
        Xi'an & $+0.00999$ & {\boldmath$+0.09081$} & $+0.04906$ & $+0.00987$ & $+0.06181$ & {\boldmath$+0.03899$} & $0.00000$ \\
        Santiago & $-0.39439$ & {\boldmath$+0.64371$} & $+0.21999$ & $-0.01227$ & $+0.13335$ & {\boldmath$+0.11597$} & $-0.00486$ \\
        Salvador & $+0.01087$ & {\boldmath$+0.26293$} & $+0.17764$ & $-0.00304$ & $+0.01056$ & {\boldmath$+0.26325$} & $-0.00495$ \\
        \bottomrule
    \end{tabular*}
    \par\smallskip
    \begin{minipage}{\linewidth}
        \footnotesize
        \textit{Note.} Each $G_{ij}$ is the mean log loss of $i$ minus that of $j$ over the full evaluation week, in nats per journey. We calculate differences before rounding. A matches candidate parameter counts and selects the number of components separately for each model. B allows up to 64 components for each model. C uses the circular weights in Eq.~\eqref{eq:circular-weights}. Bold figures compare M3 with M2 and M2c. In Xi'an the selected M5c has $p=0$ and coincides with M3.
    \end{minipage}
\end{table}

For a given number of parameters, M3 can fit twice as many mixture components as M2. At each of the six matched parameter counts, M3 had lower loss than M2 in all three cities. With a common limit of 64 components, M2 selected 64 in each city. The advantage of alignment narrowed in every city and remained positive (panel B).

Santiago shows how much the comparison depends on the way a forecast uses bearing. Adding bearing directly to M1 raised loss by 0.39439 nats per journey. This accounts for the unusually large gain over M2 relative to the gain of 0.24933 over M1 (Eq.~\eqref{eq:gain-decomposition}). Giving more weight to components associated with similar bearings (M2c) improved on M1 in all three cities. The gain from alignment over M2c fell to 0.11597 in Santiago and 0.03899 in Xi'an. In Salvador it barely changed, at 0.26325 (panel C). For a given aligned forecast, improving the geographic forecast reduces the gain from pooling by the same amount (Proposition~\ref{prop:alignment}).

M3 outperformed both M2 and M2c on each of the seven evaluation days in every city. Omitting each day in turn left the mean gain over M2 between 0.08929 and 0.09241 in Xi'an, 0.63866 and 0.65133 in Santiago, and 0.26156 and 0.26454 in Salvador.

Which part of alignment accounted for the consistent gains? With the common component limit, rotating the coordinates while retaining bearing as a predictor (M5) improved on M2 only in Xi'an. Pooling across bearings after rotation improved on M2 in all three cities. Giving greater weight to similar bearings within the aligned distribution (M5c) brought no further gain over M3. For a journey in a new city, useful evidence could therefore come from passengers travelling in quite different directions elsewhere.

\subsection{Can OD bearing composition predict the gain?}
\label{sec:case-composition}

Before observing any local transfers, a planner can compare the mix of journey bearings in the target and source OD matrices. Under the sharing assumption in Proposition~\ref{prop:sharing}, the bound on the ideal gain over M1 depends on this mix and on how transfers are oriented at each distance (Eq.~\eqref{eq:harmonic-bound}). Can the difference in bearing composition alone anticipate the gain when both forecasts use bearing?

\begin{figure}[pos=htbp]
    \centering
    \includegraphics[width=\linewidth]{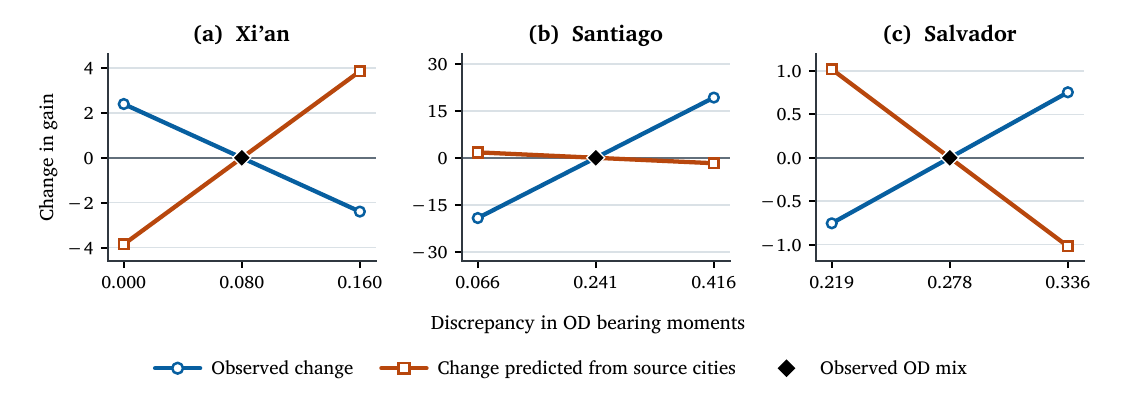}
    \caption{Change in the alignment gain $G_{23}$ as the gap in OD bearing moments widens. Circles show observed changes and squares show changes predicted from the source cities. Each is measured from the original mix (black diamond) in thousandths of a nat per journey. Axis ranges differ across cities.}
    \label{fig:bearing-composition}
\end{figure}

We changed the mix of journeys in each target city while keeping their recorded second boardings and both forecasts fixed (Fig.~\ref{fig:bearing-composition}). As the gap in bearing moments widened, the gain over M2 fell from 0.09320 to 0.08842 nats per journey in Xi'an and rose from 0.26218 to 0.26369 in Salvador. Santiago saw the largest increase, from 0.62449 to 0.66294. M3 retained its advantage throughout. In every city the relationship estimated from the sources predicted a change in the opposite direction to the one observed.

\begin{figure}[pos=htbp]
    \centering
    \includegraphics[width=\linewidth]{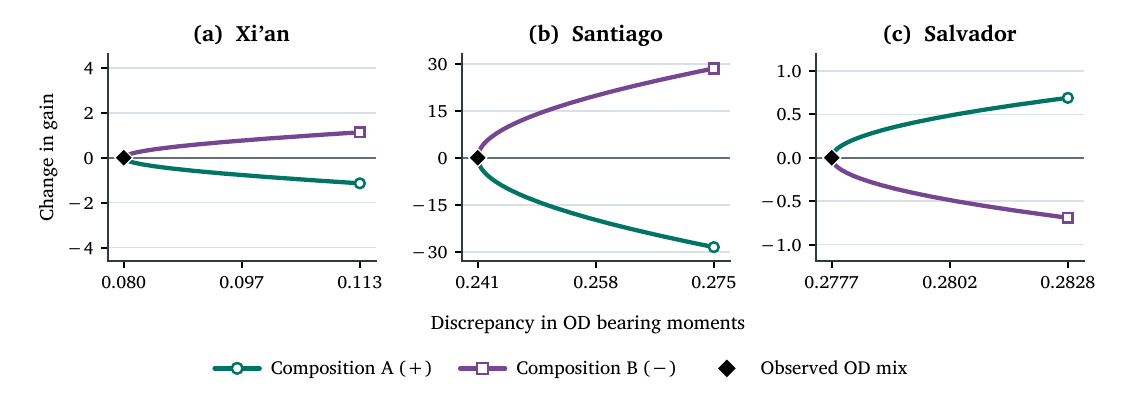}
    \caption{Changes in $G_{23}$ for two mixes of OD bearings equally far from the sources. A and B follow the $+$ and $-$ paths in Eqs.~\eqref{eq:paired-paths} and~\eqref{eq:path-gains}. Changes from the observed mix (black diamond) are in thousandths of a nat per journey. Each city has the same vertical scale as in Fig.~\ref{fig:bearing-composition}.}
    \label{fig:equal-discrepancy}
\end{figure}

Two changes in travel demand can widen the gap by the same amount. One may make journeys along a particular axis more frequent, while the other gives greater weight to journeys along a different axis. The two sets of passengers may use different connections. In Fig.~\ref{fig:equal-discrepancy} we vary which bearings gain weight while keeping the discrepancy from the sources the same for mixes A and B at each step.

At the ends of the two paths ($s=1$), Santiago had a discrepancy of 0.27453 for both mixes. The gain was 0.61519 for mix A and 0.67224 for mix B. The separation of 0.05704 nats per journey exceeded the entire change of 0.03846 across the range of discrepancies in Fig.~\ref{fig:bearing-composition}b. The separation was smaller in Xi'an (0.00227) and Salvador (0.00138). Omitting each day in turn preserved the ordering. Mix B gave the larger gain in Xi'an and Santiago, and mix A in Salvador.

The OD matrix identifies which journeys become more frequent. At a given gap in bearing moments, the gain depended on how well each forecast located transfers on the journeys gaining or losing weight. The first local records of where passengers change buses give a city a way to assess that performance and to revise its forecast.

\subsection{What changes as local observations accumulate?}
\label{sec:case-local}

A city with a small sample of second boardings can retain the forecast from the two source cities, calibrate it with the local records or use those records to fit a new distribution. We first hold the total number of training journeys fixed to see how much the value of alignment depends on where the journeys were observed.

\begin{figure}[pos=htbp]
    \centering
    \includegraphics[width=\linewidth]{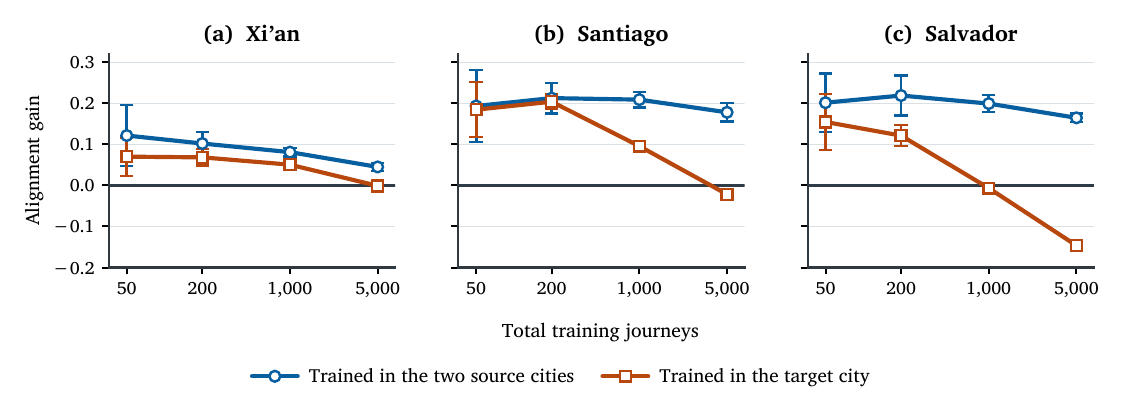}
    \caption{Alignment gain $G_{23}$ for kernel forecasts trained on equal numbers of source or target journeys. Points show means in nats per journey and error bars one standard deviation across 50 paired draws for 16,384 fixed evaluation journeys per city. The horizontal axis is logarithmic.}
    \label{fig:training-source}
\end{figure}

Alignment helped more with journeys from other cities than with the same number of local journeys at all four sample sizes in all three cities (Fig.~\ref{fig:training-source}). The largest difference arose in Salvador. With 5,000 journeys the gain over M2 was $+0.16470$ nats per journey with source data and $-0.14649$ with local data. Alignment thus narrowed the loss gap between training elsewhere and training locally by 0.31119 in Salvador, 0.04608 in Xi'an and 0.19985 in Santiago at this sample size (Eq.~\eqref{eq:training-gap}).

With 5,000 local journeys, the geographic kernel forecast M2 had lower loss than M3 in all 50 draws in Santiago and Salvador. In Santiago the ranking depended on how strongly the forecasts smoothed over differences in location, length and bearing. Retaining the bandwidths and the M2 angular concentration chosen in the source cities changed the mean gain from $-0.02176$ to $+0.09142$. In Salvador it remained negative ($-0.05741$). In Xi'an the two local fits were close. The mean gain of $-0.00104$ was small relative to its standard deviation across draws (0.01460) and its Monte Carlo standard error (0.00206). Retaining the source settings gave $+0.01852$.

A different picture emerged when we fitted Gaussian mixtures to the entire local history. Over the full evaluation weeks, M3 outperformed M2 by 0.10172 nats per journey in Xi'an, 0.67478 in Santiago and 0.12398 in Salvador. This comparison changes both the sample size and the density model. A city with only a few local records can instead keep the source mixtures and ask how soon a correction would help.

\begin{figure}[pos=htbp]
    \centering
    \includegraphics[width=\linewidth]{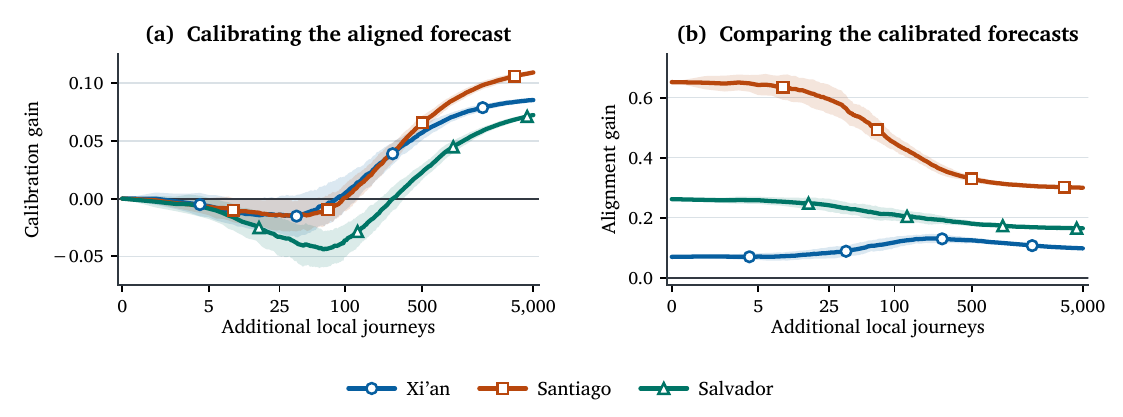}
    \caption{Local calibration of the source mixtures. (a) Gain $U_3(n)$ over the initial M3. (b) Gain $G_{23}(n)$ over M2 given the same local records. Lines and bands show means and one standard deviation in nats per journey across 50 paired draws on the samples in Fig.~\ref{fig:training-source}. Ticks give counts on a $\log(1+n)$ scale.}
    \label{fig:local-observations}
\end{figure}

Figure~\ref{fig:local-observations}a compares each revision of M3 with the forecast the city had before observing any local transfers. With 25 local journeys, calibration raised the mean loss of M3 in every city. The mean gain turned positive at 84 observations in Xi'an, 97 in Santiago and 272 in Salvador and remained positive through 5,000. At those points only 25, 26 and 25 of the 50 draws benefited, respectively. By 500 journeys every draw benefited in each city, with mean gains of 0.05712, 0.06555 and 0.02292 nats per journey. A positive average emerged well before the benefit was consistent across samples.

Figure~\ref{fig:local-observations}b asks which forecast performs better when both use the same local records. The initial gain $G_{23}(0)$ was 0.06949 in Xi'an, 0.65199 in Santiago and 0.26192 in Salvador. These values refer to the fixed samples of 16,384 journeys per city, while Table~\ref{tab:bearing-controls} reports full-week means. M3 had lower loss than M2 at every step in every draw. In Salvador, for example, 100 observations gave calibrated M3 a mean advantage of 0.21006 nats per journey over calibrated M2. Yet the revision raised the mean loss of M3 by 0.03639. The initial M3 gave the lowest loss of the three in every draw. A planner choosing between the two calibrated forecasts would have missed the best prediction available for these passengers.

\FloatBarrier
Would the city do better to fit a new model to the same local records? At 50, 200 and 1,000 local journeys, calibrated M3 retained both full source histories and achieved lower mean loss than all five local kernel forecasts in each city. With just 50 records, leaving M3 unchanged gave the lowest mean loss in all three cities. In Salvador, for example, the initial forecast, the calibrated forecast and the best local fit gave mean losses of 3.92930, 3.97049 and 4.22404, respectively. At this stage the city gained from borrowing the distribution and lost from revising it.

With 5,000 local journeys, calibrated M3 still improved on local M2 by 0.02119 nats per journey in Xi'an and 0.07860 in Santiago. In Salvador two local forecasts overtook calibrated M3. M2 reduced loss by 0.08433 and M5 by 0.06696. Both allowed transfer locations to vary with bearing, M2 in geographic coordinates and M5 in aligned coordinates. For passengers travelling the same OD distance in different directions, these local fits could distinguish where along the journey boardings were concentrated. Calibrated M3 still pooled those journeys.

\FloatBarrier
\section{Discussion}
\label{sec:discussion}

\subsection{Spatial regularities in transfer behaviour}
\label{sec:discussion-geometry}

The two passengers in Section~\ref{sec:introduction} could both follow a direct path and still need better connections at opposite ends of their journey. One might take a short feeder ride to reach a trunk service, while the other might ride the trunk service most of the way before changing to a local bus. A preference for direct routes, as studied by \citet{raveau2011topological} in the Santiago Metro, could help explain why both passengers stay close to the OD line. Whether they are joining or leaving the trunk service may tell us more about where along that line they change.

This distinction helps interpret the elongated distribution that \citet{li2027transfer} found in Xi'an. There, turning the forecast with the journey improved lateral prediction but reduced accuracy along the OD line relative to M1 (Table~\ref{tab:spatial-gains}). In Santiago the two concentrations near opposite ends of the segment in Fig.~\ref{fig:observed-transfers} could arise even if each OD pair had only one convenient connection. Pooling OD pairs with short first legs and others with short second legs can produce both peaks. A planner choosing where to improve a connection needs to know which journeys contribute to each peak.

In all three cities the mean distance from the OD line grew less than proportionally with OD distance (Fig.~\ref{fig:distance-profiles}b). Passengers on longer journeys therefore changed buses farther from the line in kilometres but closer in the relative coordinates of \citet{chia2020transfer}. The spacing of parallel routes, for instance, may influence how far passengers travel to reach a connecting service, even when the distances they subsequently travel on it differ considerably. Both M3 and M4 condition on OD distance and can accommodate this slower growth. Scaling changes how a finite mixture approximates the distribution across lengths, which helps explain why its benefit varied with the number of components and the range of distances.

\subsection{Conditions for sharing transfer distributions across cities}
\label{sec:discussion-sharing}

Suppose most journeys run eastwards in the source cities and northwards in the target city, as in Section~\ref{sec:introduction}. If most source transfers lie along the OD line, averaging geographic displacements over source bearings may concentrate probability east and west of the midpoint. Alignment turns that concentration towards the north and south. Under the sharing and exact estimation assumptions of Proposition~\ref{prop:sharing}, this rotation recovers the target distribution. At lengths where transfers have little preferred orientation, a shift in the prevailing OD axis contributes little to the lower bound on the gain over M1 (Eq.~\eqref{eq:harmonic-bound}).

A fixed east--west corridor changes the comparison. Transfers along it could lie close to the OD line for eastbound passengers and far to either side for northbound passengers travelling the same distance. A geographic model can learn this difference, but the corridor may have no counterpart in the target city. In the terminology of \citet{bekhor2009transferability}, the model specification that turns the distribution with the journey may carry over more readily than the estimated effect of bearing. This could explain the larger gains from alignment with external training data in Fig.~\ref{fig:training-source}. As the geographic forecast improves, the saving in approximation and transfer error may fall below the cost of pooling (Proposition~\ref{prop:alignment}). In Santiago, weighting components by angular similarity substantially narrowed the advantage of alignment (Table~\ref{tab:bearing-controls}).

Similar volumes of northbound travel can generate demand for several connections along the OD line on one network and for a single crossing well to one side on another. The OD matrix leaves these opportunities for changing buses unspecified. Even with the recorded transfers held fixed, as in Figs.~\ref{fig:bearing-composition} and~\ref{fig:equal-discrepancy}, shifting demand between journeys with similar gains has little effect on the average gain, however different their bearings. A smaller shift between journeys with quite different gains can matter more. Observations of second boardings help a planner distinguish these cases.

\subsection{The value of local transfer observations}
\label{sec:discussion-local}

The first observations may reveal a local discrepancy before they support a useful correction elsewhere. Suppose several passengers change buses near the origin and their positions along the journey have low ranks in the predicted distribution. Following the recalibration principle of \citet{graziani2021recalibration}, we use those ranks to revise subsequent forecasts. Here the revision assigns more probability to low ranks on other journeys of similar length. A sample that happened to include many passengers on one feeder service could thus spread a feature of that connection across the city.

An agency can score existing forecasts on each new boarding before using it to revise them. A locally fitted alternative tells the agency how well it could do with the same local records alone. Retaining the original forecast reveals the benefit of the revision itself. In Fig.~\ref{fig:local-observations}, the better of the two calibrated forecasts was clear at sample sizes for which the choice between updating and waiting still varied across draws. That variation matters to a planner with a single local sample.

The preferred way to transfer a travel model may change as local records accumulate \citep{karasmaa2007transfer}. Both local models that overtook calibrated M3 in Salvador allowed the distribution to vary with bearing (Section~\ref{sec:case-local}). M5 did so after alignment. A city can thus retain the OD line as a spatial reference while allowing transfers on journeys in different directions to concentrate at different points along it. How much weight a model gives to nearby locations, lengths and bearings also matters. In Santiago, changing these weights reversed the ranking of the two local kernel forecasts in Fig.~\ref{fig:training-source}.

\subsection{Scope and extensions}
\label{sec:discussion-scope}

Each city contributes one evaluation week, with different observation periods and methods of reconstructing journeys (Table~\ref{tab:sample}). Stop spacing and the concentration of services at interchanges can affect the density at a recorded boarding. The paired comparisons hold these conditions fixed. To assess demand at an interchange, an agency can integrate each forecast over the surrounding area (Eq.~\eqref{eq:forecast-probability}) and sum the probabilities across journeys. Checking these sums against subsequent counts would show whether better predictions for individual passengers also improve estimates of total second boardings there.

Route alignments, stop locations and service frequencies could help distinguish a preference for direct paths from a scarcity of connections away from the OD line. One test would compare journeys of similar length and bearing for which feasible connections differ in lateral spread. If boardings remain close to the line even where frequent services offer connections farther away, the available stops alone would explain only part of that concentration.

\section{Conclusions}
\label{sec:conclusions}

The line joining a passenger's origin and destination gives cities a common spatial reference for predicting where that passenger will change buses. Aligning journeys by bearing lets observations from many directions inform the same prediction. Pooling lowers expected log loss precisely when the saving in approximation and transfer error exceeds the information that bearing retains about the aligned location after accounting for OD distance.

In Xi'an, Santiago and Salvador, alignment improved cross-city prediction when both forecasts used the same endpoints. Differences in OD bearing moments alone could not predict the size of the gain. Relative to a forecast that omitted bearing, the most consistent improvement concerned lateral position. Mean lateral distance grew less than proportionally with OD distance. The effect of dividing both coordinates by OD distance varied with the distance range and model specification.

At each training sample size examined, alignment helped more with external than with local data. With 50 local journeys, the initial forecast had lower mean loss in all three cities than either its calibrated version or any of the five local kernel forecasts. With 500 local journeys, calibration improved on that forecast in every draw. An agency can estimate the number of second boardings around an interchange by summing the probabilities over all single-transfer journeys. It can retain the initial forecast as a benchmark and adopt a revision when it predicts subsequent boardings more accurately.

\section*{Declaration of interest statement}
The authors declare that they have no known competing financial interests or personal relationships that could have appeared to influence the work reported in this paper.

\section*{Code availability}
The repository at \url{https://github.com/iYueLiu/OTD-Bus-Transfer-Prediction} contains the Python code for fitting and calibrating the forecasts, aggregate results and instructions for obtaining the journey records. The interactive figures at \mbox{\url{https://iyueliu.github.io/OTD-Bus-Transfer-Prediction/}} let readers vary OD distance, journey bearing and local sample size.



\appendix
\numberwithin{equation}{section}
\renewcommand{\thesection}{Appendix~\Alph{section}}
\renewcommand{\thesubsection}{\Alph{section}.\arabic{subsection}}
\renewcommand{\theequation}{\Alph{section}.\arabic{equation}}
\renewcommand{\theHequation}{\theHsection.\arabic{equation}}

\section{Proofs and derivations}
\label{app:proofs}

\subsection{Gain under a shared aligned distribution}
\label{app:sharing}

\textit{Proof of Proposition~\ref{prop:sharing}.}
Fix an OD distance $\ell$ in the target population. Absolute continuity of the target length distribution with respect to each source length distribution ensures that both source conditional laws are defined for almost every such $\ell$. Let $\mathsf p_\ell$ denote the density of $\mathsf P_\ell$ in Eq.~\eqref{eq:shared-law} and let $P_s^\Phi(\cdot\mid\ell)$ be the equal mixture of the two source bearing distributions conditional on this distance. Since $\mathbf V=R_\Phi\mathbf H$ and rotations preserve area, the two densities evaluated by M3 and M1 under exact recovery are
\begin{align}
    p_t^V(\mathbf v\mid\ell,\phi)
       &=\mathsf p_\ell(R_{-\phi}\mathbf v), \label{eq:app-rotated-law}\\
    p_s^V(\mathbf v\mid\ell)
       &=\int\mathsf p_\ell(R_{-\varphi}\mathbf v)\,P_s^\Phi(d\varphi\mid\ell).
       \label{eq:app-bearing-mixture}
\end{align}
The first uses the bearing of the target journey. The second averages over the bearings of source journeys. Both map densities depend on the midpoint only through $\mathbf v=\mathbf t-\mathbf m$. Taking the conditional expectation of their log ratio at each $(L,\Phi)$ and then averaging gives
\begin{equation}
    G_{13}^{*}=\mathbb E_{t,L,\Phi}D_{\mathrm{KL}}\!\left(
    P_t^V(\cdot\mid L,\Phi)\,\Vert\,P_s^V(\cdot\mid L)\right).
    \label{eq:app-oracle-kl}
\end{equation}
The first term on the right of Eq.~\eqref{eq:oracle-log-ratio} has expectation $I_t(\mathbf V;\Phi\mid L)$. Averaging $p_t^V(\cdot\mid L,\Phi)$ over target bearings gives $p_t^V(\cdot\mid L)$. The conditional expectation of the second term given $L$ is therefore $D_{\mathrm{KL}}(P_t^V(\cdot\mid L)\,\Vert\,P_s^V(\cdot\mid L))$. Averaging over $L$ proves Eq.~\eqref{eq:oracle-gain}. By Eq.~\eqref{eq:app-oracle-kl}, equality holds precisely when $P_t^V(\cdot\mid L,\Phi)=P_s^V(\cdot\mid L)$ for almost every target $(L,\Phi)$. Invariance of $\mathsf P_\ell$ under all rotations at almost every target length suffices.

If instead the cities share a common law of $\mathbf V$ at each length and this law is independent of bearing given length, M1 recovers the target conditional law. In aligned coordinates M3 then averages over source bearings. Writing $P_s^H$ for the equal mixture of the two aligned source laws at each length and reversing the log ratio gives
\begin{equation}
    G_{13}^{*}=-I_t(\mathbf H;\Phi\mid L)
    -\mathbb E_{t,L}D_{\mathrm{KL}}\!\left(P_t^H(\cdot\mid L)\,\Vert\,P_s^H(\cdot\mid L)\right)\leq0 .
    \label{eq:app-fixed-law}
\end{equation}

\textit{Angular moments.}
Return to Eq.~\eqref{eq:shared-law}. For an integer $k\geq1$, put $\chi_k(\mathbf v)=e^{\mathrm i k\arg\mathbf v}$ for $\mathbf v\ne\mathbf 0$ and $\chi_k(\mathbf 0)=0$. At $(\ell,\phi)$ write $P=P_t^V(\cdot\mid\ell,\phi)$ and $Q=P_s^V(\cdot\mid\ell)$. Since $\chi_k(R_\phi\mathbf h)=e^{\mathrm i k\phi}\chi_k(\mathbf h)$, Eqs.~\eqref{eq:app-rotated-law} and~\eqref{eq:app-bearing-mixture} give
\begin{equation}
    \mathbb E_P\chi_k-\mathbb E_Q\chi_k
      =w_k(\ell)\bigl(e^{\mathrm i k\phi}-m_{s,k}(\ell)\bigr).
    \label{eq:app-moment-difference}
\end{equation}
With $\|P-Q\|_{\mathrm{TV}}=\sup_B|P(B)-Q(B)|$, the bound $|\chi_k|\leq1$ and Pinsker's inequality for natural logarithms give
\begin{equation}
    \bigl|\mathbb E_P\chi_k-\mathbb E_Q\chi_k\bigr|^2
       \leq 4\|P-Q\|_{\mathrm{TV}}^2\leq 2D_{\mathrm{KL}}(P\,\Vert\,Q).
    \label{eq:app-pinsker}
\end{equation}
Centring the target bearing feature at its conditional mean $m_{t,k}(L)$ eliminates the cross term, so
\begin{equation}
    \mathbb E_t\!\left[\left|e^{\mathrm i k\Phi}-m_{s,k}(L)\right|^2\mid L\right]
      =1-|m_{t,k}(L)|^2+|m_{t,k}(L)-m_{s,k}(L)|^2=\Delta_k(L).
    \label{eq:app-moment-average}
\end{equation}
Substituting Eq.~\eqref{eq:app-moment-difference} into Eq.~\eqref{eq:app-pinsker} and averaging over target bearings and lengths gives the lower bound in Eq.~\eqref{eq:harmonic-bound} via Eqs.~\eqref{eq:app-oracle-kl} and~\eqref{eq:app-moment-average}.

\subsection{Equal information and the orientation criterion}
\label{app:alignment}

\textit{Proof of Proposition~\ref{prop:alignment}.}
Fix the fitted forecasts and allow the distribution of $\mathbf H$ to vary with both city and bearing. In aligned kilometres, a displacement $\mathbf h$ corresponds to the map location $\mathbf m+R_\phi\mathbf h$. By Eq.~\eqref{eq:map-density}, the densities in Eqs.~\eqref{eq:geographic-fit} and~\eqref{eq:aligned-fit} are
\begin{align}
    \widehat p_2^H(\mathbf h\mid\ell,\phi)
       &=L_0^{-2}\widehat q_2(R_\phi\mathbf h/L_0\mid\mathbf c_2), \label{eq:app-density-two}\\
    \widehat p_3^H(\mathbf h\mid\ell)
       &=L_0^{-2}\widehat q_3(\mathbf h/L_0\mid\mathbf c_3), \label{eq:app-density-three}
\end{align}
where $\mathbf c_2=(r,\cos\phi,\sin\phi)$, $\mathbf c_3=r$ and $r=\log(\ell/L_0)$. Each density therefore equals its map density at the corresponding location. Write $\mathcal H_t$ for conditional differential entropy in the target city. Adding and subtracting the log of the true density under each conditioning set in Eq.~\eqref{eq:expected-log-loss} gives
\begin{align}
    \mathcal L_2&=\mathcal H_t(\mathbf H\mid L,\Phi)+\mathcal K_2, \label{eq:app-loss-two}\\
    \mathcal L_3&=\mathcal H_t(\mathbf H\mid L)+\mathcal K_3. \label{eq:app-loss-three}
\end{align}
M3 uses one aligned density for all bearings at each length. The increase in conditional entropy from pooling is
\begin{equation}
    \mathcal H_t(\mathbf H\mid L)-\mathcal H_t(\mathbf H\mid L,\Phi)
      =\mathbb E_t\!\left[\log\frac{p_t^H(\mathbf H\mid L,\Phi)}{p_t^H(\mathbf H\mid L)}\right]
      =I_t(\mathbf H;\Phi\mid L).
    \label{eq:app-entropy}
\end{equation}
Subtracting Eq.~\eqref{eq:app-loss-three} from Eq.~\eqref{eq:app-loss-two} gives Eq.~\eqref{eq:alignment-gain} and hence Eq.~\eqref{eq:alignment-condition}. The forecasts tie exactly when $\mathcal K_2-\mathcal K_3=I_t(\mathbf H;\Phi\mid L)$. If M2 recovers the target conditional density, $\mathcal K_2=0$, so a tie occurs only if $\mathcal K_3=0$ and $I_t(\mathbf H;\Phi\mid L)=0$. Under Eq.~\eqref{eq:shared-law}, exact recovery by both models gives identical map densities.

\textit{Orientation of the forecast ellipse.}
At fixed $(\ell,\phi)$, let $\mathbf S=\mathbb E_t[\mathbf V\mathbf V^\top\mid L=\ell,\Phi=\phi]$ be finite. Since the two Gaussian forecasts are centred at the OD midpoint, $\mathbf S$ includes the outer product of the conditional mean displacement with itself. Let $\mathbf e_\alpha$ be the unit vector at angle $\alpha$ from the fixed major axis. A forecast with principal variances $a>b>0$ and major axis $\mathbf e_\alpha$ has precision matrix
\begin{equation}
    \boldsymbol\Sigma_\alpha^{-1}
       =b^{-1}\mathbf I_2+(a^{-1}-b^{-1})\mathbf e_\alpha\mathbf e_\alpha^\top .
    \label{eq:app-precision}
\end{equation}
Both covariance determinants equal $ab$. Taking the expectation of the difference of the two Gaussian quadratic terms gives
\begin{equation}
    \begin{aligned}
      G_{\mathrm{ell}}(\ell,\phi)
        &=\tfrac12\operatorname{tr}\!\left[
          (\boldsymbol\Sigma_0^{-1}-\boldsymbol\Sigma_\omega^{-1})\mathbf S\right]\\
        &=\tfrac12(b^{-1}-a^{-1})
          \left(\mathbf e_\omega^\top\mathbf S\mathbf e_\omega-
                \mathbf e_0^\top\mathbf S\mathbf e_0\right).
    \end{aligned}
    \label{eq:app-trace}
\end{equation}
In the eigenbasis of $\mathbf S$, the projected second moment is $s_2+(s_1-s_2)\cos^2(\gamma-\alpha)$. Substitution gives Eq.~\eqref{eq:ellipse-gain}, with angular factor
\begin{equation}
    \sin^2\gamma-\sin^2(\gamma-\omega)=\sin\omega\sin(2\gamma-\omega).
    \label{eq:app-angle}
\end{equation}
Choose $\gamma,\omega\in[0,\pi)$. If $s_1>s_2$ and $0<\omega<\pi$, the gain is positive exactly when $0<2\gamma-\omega<\pi$, which gives Eq.~\eqref{eq:ellipse-criterion}. The two endpoints of this interval give the bisectors in Fig.~\ref{fig:orientation-loss}b. Coincident forecast axes or $s_1=s_2$ give equal loss for every orientation.

\subsection{Normalisation after calibration}
\label{app:calibration}

Fix the local sample and the conditioning variables $\mathbf c_j$. The initial Gaussian mixture in Eq.~\eqref{eq:source-forecast} has a positive density for nonsingular component covariances. Its first marginal distribution function is strictly increasing in $x_1$, and the second conditional distribution function is strictly increasing in $x_2$ for each $x_1$. The sequential ranks in Section~\ref{sec:source-calibration} therefore map $\mathbb R^2$ bijectively onto $(0,1)^2$. Since $\partial u_1/\partial x_2=0$, the Jacobian is triangular and
\begin{equation}
    \det\frac{\partial(u_1,u_2)}{\partial(x_1,x_2)}
       =\frac{\partial Q_1(x_1\mid\mathbf c_j)}{\partial x_1}
        \frac{\partial Q_2(x_2\mid x_1,\mathbf c_j)}{\partial x_2}
       =\widehat q_{j,0}(\mathbf x\mid\mathbf c_j).
    \label{eq:app-rank-jacobian}
\end{equation}

For $0<d\leq1$, write the reflected kernel in Eq.~\eqref{eq:rank-kernel} as $k_d(u,v)=J_d(u-v)+J_d(u+v)$, where
\begin{equation}
    J_d(z)=\frac{d}{1+d^2-(1-d^2)\cos(\pi z)} .
    \label{eq:app-kernel-half}
\end{equation}
The function $J_d$ is even and has period two. For every $v\in[0,1]$, reflection, periodicity and the substitution $\zeta=\tan(\pi z/2)$ give
\begin{equation}
    \int_0^1 k_d(u,v)\,\mathrm du
       =\int_{-1}^{1}J_d(u-v)\,\mathrm du
       =\int_{-1}^{1}J_d(z)\,\mathrm dz
       =\frac{d}{\pi}\int_{-\infty}^{\infty}\frac{\mathrm d\zeta}{d^2+\zeta^2}=1 .
    \label{eq:app-reflected-mass}
\end{equation}
At fixed $r$ the weights in Eq.~\eqref{eq:rank-factor} are constant in $u$. Each nonnegative factor $\psi_{k,n}$ thus integrates to one, including at $n=0$. Applying Eq.~\eqref{eq:app-rank-jacobian} to the update in Eq.~\eqref{eq:rank-update} gives
\begin{equation}
    \int_{\mathbb R^2}\widehat q_{j,n}(\mathbf x\mid\mathbf c_j)\,\mathrm d\mathbf x
       =\int_0^1\!\int_0^1\psi_{1,n}(u_1\mid r)\psi_{2,n}(u_2\mid r)\,\mathrm du_2\,\mathrm du_1=1 .
    \label{eq:app-unit-square}
\end{equation}
On returning to the map, the area element $\mathrm d\mathbf t=h_j^2\,\mathrm d\mathbf x$ cancels the factor $h_j^{-2}$ in Eq.~\eqref{eq:map-density}. The calibrated forecast therefore assigns total probability one to the plane for every OD pair.

\section{Estimation and experimental design}
\label{app:estimation}

\subsection{Coordinate units and observed densities}
\label{app:coordinates}

The projected coordinate systems are EPSG 32649 for Xi'an and EPSG 31984 for Salvador. For Santiago we retain the supplied coordinates in metres and use UTM zone 19S for the map overlay in Fig.~\ref{fig:study-areas}. We express displacements in kilometres.

For Fig.~\ref{fig:observed-transfers}, we count second boardings on $[-2,2]^2$ in squares of side 0.0125 in $(\xi,y)$, smooth the counts with a Gaussian kernel of standard deviation 0.025 and divide by the cell area and the number of journeys in the full evaluation week. The window $|\xi|<1.25$, $|y|<1.10$ contains 96.05\% of journeys in Xi'an, 99.94\% in Santiago and 98.65\% in Salvador. The three panels share a square-root colour scale. For prediction we evaluate the continuous density in Eq.~\eqref{eq:map-density} at each recorded second boarding.

Write $\mathbf H=(H_\parallel,H_\perp)^\top$. A transfer projects beyond the OD segment if $(\mathbf T-\mathbf O)^\top(\mathbf D-\mathbf O)<0$ or $(\mathbf T-\mathbf D)^\top(\mathbf D-\mathbf O)>0$. In Fig.~\ref{fig:distance-profiles} we average this indicator and $|H_\perp|=L|y|$ with weights proportional to $\exp[-\lambda_{\mathrm{plot}}(r-r_i)^2]$. For these curves we select the smoothing coefficient by sequential prediction between sources using the length-normalised response. The values of $\lambda_{\mathrm{plot}}$ are 5.94456, 7.23763 and 6.16119 in the same city order.

To estimate the elasticity of perpendicular distance, let $\mathbf W(\phi)=(\cos\phi,\sin\phi,\cos 2\phi,\sin 2\phi)^\top$. In each city we fit the conditional mean
\begin{equation}
    \mu(r,\phi)=\mathbb E[|H_\perp|\mid r,\Phi=\phi]
    =\exp\{b_0+\boldsymbol\beta^\top\mathbf W(\phi)+\gamma_L r\}.
    \label{eq:b-lateral}
\end{equation}
We minimise the mean of $\mu_i-|H_{\perp,i}|\log\mu_i$ over the two historical weeks, where $\mu_i=\mu(r_i,\Phi_i)$. We refit the intercept and bearing coefficients with $\gamma_L$ fixed at zero and at one and compare the three fits by the same loss in the final week.

For the marginal scores in Table~\ref{tab:spatial-gains}, we express each conditional Gaussian component of M1 and M3 in kilometres along and across the OD line and integrate out the other coordinate. For the ellipse comparison, we smooth $H_\parallel^2$ and $H_\perp^2$ in each source with weights proportional to $\cos^{16}\{\pi(r-r_i)/(2\log 20)\}$ and average the two source estimates equally. Write $v_{\parallel,i}$ and $v_{\perp,i}$ for the resulting second moments at target length $L_i$. Expanding the Gaussian quadratic form gives the direction of the first axis that minimises mean loss over the target week,
\begin{equation}
    \alpha_*=\tfrac12\arg\!\left[\sum_i
    (v_{\perp,i}^{-1}-v_{\parallel,i}^{-1})
    (V_{E,i}+\mathrm i V_{N,i})^2\right]\pmod{\pi},
    \label{eq:b-fixed}
\end{equation}
where $V_{E,i}$ and $V_{N,i}$ are the east and north components of $\mathbf V_i$ and $\mathrm i^2=-1$. If the sum vanishes, every fixed direction gives the same loss. We retain the fitted order of the two moments. For 3.46\% of journeys in Xi'an, $v_{\parallel,i}<v_{\perp,i}$. The major axes then lie perpendicular to $\alpha_*$ and to the OD line, respectively. In Eq.~\eqref{eq:ellipse-gain} we measure $\gamma$ from the fixed major axis and $\omega$ from that axis to the rotating major axis.

\subsection{Mixtures, bearing and model selection}
\label{app:mixtures}

Counting the means, full covariance matrices and $K-1$ free mixing proportions gives $10K-1$ parameters per source for M1, M3 and M4 and $20K-1$ for M2 and M5. To match these counts in panel A of Table~\ref{tab:bearing-controls}, we pair $K=2,4,8,16,32,64$ in three dimensions with $K=1,2,4,8,16,32$ in five. Panel B allows both sets of models to use all powers of two from 1 to 64.

For $K=1$ we use the sample moments. For $K>1$ we initialise expectation--maximisation with three $K$-means partitions and retain the converged fit with the highest joint likelihood. We bound covariance eigenvalues below by $10^{-4}$ and stop when the mean log likelihood changes by less than $10^{-4}$ per journey, allowing up to 300 iterations. We use the same fit wherever the data and the specification coincide.

We score each source mixture on the historical journeys of the other source. For each model we select one $K$ for both cities by minimising the average of the two mean geographic log losses, breaking ties in favour of the smaller $K$. In M1--M5 order, the matched budgets select $(8,32,8,32,2)$ for Xi'an, $(16,4,32,32,2)$ for Santiago and $(4,32,8,64,32)$ for Salvador.

For panel C we apply the same criterion to pairs $(K,p)$ in Eq.~\eqref{eq:bearing-weight}, using the candidate values of $K$ in panel B and $p\in\{0,1,2,4,8,16,32,64,128\}$. In the same city order, M2c selects $(64,64)$, $(64,32)$ and $(4,64)$, and M5c selects $(8,0)$, $(16,128)$ and $(8,128)$. In Xi'an, M5c thus gives each component exactly the weight it receives under M3.

For the sensitivity analysis in Section~\ref{sec:case-geometry}, we select a common $K$ using the scaled coordinates of M4 over $1\leq L<20$~km. Starting at one component, we double $K$ up to 64 and retain the preceding value at the first failure to improve the mean loss between sources. This gives 4, 32 and 4 components per source for Xi'an, Santiago and Salvador, respectively. We use these counts for M1, M3 and M4 over both distance ranges. For the separate comparison using each target's full history, we fit one local mixture per model with the M2 and M3 counts selected in panel A.

To choose the calibration parameters, we draw $N=5{,}000$ historical journeys without replacement from each source. Both M2 and M3 use the same two sequences. For sequence $s$, the other source's mixture gives the ranks $u_{ki}^{(s)}$ of journey $i$. Its correction $\psi_{k,i-1}^{(s)}$ in Eq.~\eqref{eq:rank-factor} uses only the preceding $i-1$ journeys. The initial log density in Eq.~\eqref{eq:rank-update} is constant with respect to the calibration parameters, so the part of mean log loss that determines their values is
\begin{equation}
    \mathcal J(d,\lambda,\kappa)=
    -\frac{1}{2N}\sum_{s=1}^2\sum_{i=1}^N\sum_{k=1}^2
    \log\psi_{k,i-1}^{(s)}\bigl(u_{ki}^{(s)}\mid r_i^{(s)}\bigr).
    \label{eq:b-calibration}
\end{equation}
The first journey in each sequence contributes zero because both corrections equal one. For each model we minimise $\mathcal J$ on the log scale from $(d,\lambda,\kappa)=(0.2,1,1)$. We keep the fitted parameters fixed across target draws and apply the update to the two-source density in Eq.~\eqref{eq:source-forecast}.

\subsection{Reweighting and training draws}
\label{app:draws}

For Figs.~\ref{fig:bearing-composition} and~\ref{fig:equal-discrepancy} we orthonormalise $1,r,r^2,r^3$ over the target week to obtain $\mathbf X(r)$. We regress $\mathbf W(\Phi)$ on this basis in each source's historical sample, with fitted values $\mathbf B_s^\top\mathbf X(r)$. Since $\overline{\mathbf X\mathbf X^\top}=I$ in the target week, the difference between its coefficient matrix and the source average is
\begin{equation}
    \boldsymbol\delta=\overline{\mathbf X\mathbf W^\top}
           -\tfrac12(\mathbf B_1+\mathbf B_2).
    \label{eq:b-moments}
\end{equation}

To preserve moments of $r$ through degree $J$, we regress each entry of $\operatorname{vec}(\mathbf X\mathbf W^\top)$ on $1,r,\ldots,r^J$ in the target week. Let $\mathbf e_{J,i}$ collect the residuals for journey $i$. For a desired shift $\mathbf C$ in the bearing moments, the adjustment
\begin{equation}
    \widetilde h_{J,i}(\mathbf C)=
        \mathbf e_{J,i}^{\top}
        \left(\overline{\mathbf e_J\mathbf e_J^\top}\right)^{-1}
        \operatorname{vec}(\mathbf C)
    \label{eq:b-adjustment}
\end{equation}
has mean zero and satisfies $\overline{\widetilde h_J(\mathbf C)\mathbf X\mathbf W^\top}=\mathbf C$ by orthogonality. For Fig.~\ref{fig:bearing-composition} we take $u_i=\widetilde h_{3,i}(\boldsymbol\delta)$. The weights
\begin{equation}
    w_i(t)=1+\frac{t u_i}{\max\{1,\max_j|u_j|\}},\qquad -1\le t\le 1,
    \label{eq:b-radial}
\end{equation}
move the target moments towards or away from the source average. To predict the change in $G_{23}$, we score M2 and M3 in both sources' final weeks and regress $g_{23}$ on the 20 products of entries of $\mathbf X$ and $(1,\mathbf W^\top)$. Each source receives half the weight. We average the fitted gains at the target OD pairs using $w_i(t)$. Both the predicted and observed changes are relative to their own means at $t=0$.

For Fig.~\ref{fig:equal-discrepancy}, we differentiate the bearing gap with respect to a common rotation. For harmonic $k=1,2$ the derivative of the cosine--sine column pair $(\mathbf a,\mathbf b)$ of $\boldsymbol\delta$ is $k(-\mathbf b,\mathbf a)$. Rescaling this derivative to Frobenius norm $d_0$ gives $\boldsymbol\delta_\perp$. We now take $J=6$ because products of cubic polynomials have degree at most six. This preserves $\overline{\mathbf X\mathbf X^\top}=I$ under reweighting. Let $a_i=\widetilde h_{6,i}(\boldsymbol\delta)$ and $b_i=\widetilde h_{6,i}(\boldsymbol\delta_\perp)$. To keep weights nonnegative for every direction in the unit disc, we use the common scale
\begin{equation}
    \rho=\frac{1}{\max\{1,\max_i\sqrt{a_i^2+b_i^2}\}} .
    \label{eq:b-scale}
\end{equation}
Setting $h_{\perp,i}=\rho b_i$ gives the paired paths in Eqs.~\eqref{eq:paired-paths} and~\eqref{eq:path-gains}.

Each of the 50 paired draws in Figs.~\ref{fig:training-source} and~\ref{fig:local-observations} uses one random ordering of each city's historical journeys. A sample of size $n$ takes the first $n$ journeys in that order. For Fig.~\ref{fig:training-source} we take $m$ journeys from each source or split the first $2m$ target journeys into two groups by odd and even positions. We use the same split for all five local kernel forecasts.

The kernel response $\mathbf x_i$ is $\mathbf V_i/L_0$ for M1 and M2, $\mathbf H_i/L_0$ for M3 and M5, and $\mathbf H_i/L_i$ for M4. Each journey contributes a bivariate Cauchy density. Scaling the bivariate $t$ density with one degree of freedom \citep[Eq.~(1.1)]{kotz2004multivariate} gives
\begin{equation}
    K_\sigma(\mathbf x-\mathbf x_i)=
    \frac{1}{2\pi\sigma^2}\left(1+\frac{\|\mathbf x-\mathbf x_i\|^2}{\sigma^2}\right)^{-3/2}.
    \label{eq:b-cauchy}
\end{equation}
Within each group we average these densities with weights proportional to
\begin{equation}
    \varpi_i(r,\phi)=\frac{\exp\{-\chi[1-\cos(\phi-\Phi_i)]\}}{1+[(r-r_i)/\sigma_r]^2},
    \label{eq:b-kernel}
\end{equation}
where the angular factor is proportional to a von Mises kernel \citep{taylor2008circular}. M2 and M5 estimate the concentration $\chi\geq0$ and the other models set it to zero. Each group predicts the first $\min(m,256)$ journeys in the other. We minimise the average of the two log losses over $\sigma$, $\sigma_r$ and, where applicable, $\chi$, separately for each model, draw, sample size and training origin. The fit with $\chi=0$ remains a candidate for M2 and M5. We average the two group densities and express them on the map using Eq.~\eqref{eq:map-density}. The comparison with fixed smoothing parameters applies both source bandwidths and, for M2, the source angular concentration to the two local groups.

In Fig.~\ref{fig:local-observations}, both forecasts start with the full source mixtures. We apply Eq.~\eqref{eq:rank-update} after each successive local observation through $n=5{,}000$. At $n=2m$ we subtract the loss of calibrated M3 from that of each local kernel forecast using those same $2m$ observations and average the paired differences over draws. For each city the evaluation sample is common to both figures and to all local sample sizes, including $n=0$. For $G_{23}(0)$ the standard errors due to sampling 16,384 journeys from the evaluation week are 0.00747 nats per journey in Xi'an, 0.00928 in Santiago and 0.00500 in Salvador (Section~\ref{sec:evaluation-uncertainty}).

\bibliographystyle{cas-model2-names}
\bibliography{cas-refs}
\end{document}